\pdfoutput=1
\documentclass[11pt,onecolumn]{cleantechnicalreport}

\usepackage[authoryear,sort&compress,round]{natbib}
\usepackage{hybridfrontmatter}
\usepackage{mathtools}
\usepackage{multirow}
\usepackage[section]{placeins}
\usepackage{subcaption}
\usepackage[capitalize,noabbrev]{cleveref}

\renewcommand{\arraystretch}{1.15}

\newcommand{\reporttableformat}{%
    \centering
    \small
    \renewcommand{\arraystretch}{1}%
    \setlength{\tabcolsep}{3pt}%
}
\hypersetup{
    pdftitle={AutoRDO: Agentic Rate–Distortion Optimization for ViT Feature Coding},
    pdfauthor={Letian Zhang, Wenhan Yang, Ling-Yu Duan},
    pdfsubject={Technical Report},
    linkcolor=ReportTheme, citecolor=ReportTheme, urlcolor=ReportTheme
}

\title{AutoRDO: Agentic Rate--Distortion Optimization \mbox{for ViT Feature Coding}}
\author[1]{Letian Zhang}
\author[2]{Wenhan Yang}
\author[1,2,$\dagger$]{Ling-Yu Duan}

\makeatletter
\renewcommand{\AB@affilsepx}{\protect\\\protect\Affilfont}
\makeatother
\affil[1]{School of Computer Science, Peking University, Beijing, China}
\affil[2]{Pengcheng Laboratory, Shenzhen, China}
\newcommand{\authoremail}[1]{\href{mailto:#1}{\texttt{#1}}}
\makeatletter
\appto\@author{\\[3pt]\Affilfont
    \authoremail{zhangletian@stu.pku.edu.cn},\quad
    \authoremail{yangwh@pcl.ac.cn},\quad
    \authoremail{lingyu@pku.edu.cn}}
\makeatother
\reportauthornote{$^{\dagger}$ Corresponding author}

\begin{abstract}
Existing feature coding methods rely on experts to tailor codecs to different backbones and split points.
Repeating feature analysis, codec implementation, and rate--distortion (RD) evaluation for each setting increases development time and cost. 
This burden motivates the use of coding agents to develop and refine feature codecs autonomously.
We therefore introduce \textbf{AutoRDO}, the first agentic research platform for intermediate feature codec development. 
AutoRDO formulates codec development as a terminal task and provides a research environment with a common codec interface, literature search tools, and quantitative RD feedback.
The platform enables agents to refine their codecs within a limited research budget.
We conduct 35 research runs across multiple backbones and split points and independently evaluate the resulting codecs on several downstream tasks.
These codecs outperform the state-of-the-art baseline in 66 of 105 comparisons, with GPT-6.3 Astra achieving a mean BD-rate of $-83.52\%$.
\end{abstract}

\begin{document}
\maketitle
\suppressfloats[t]

\section{Introduction}

\begin{figure}[t]
    \centering
    \begin{subfigure}[b]{0.320\textwidth}
        \centering
        \includegraphics[width=\linewidth]{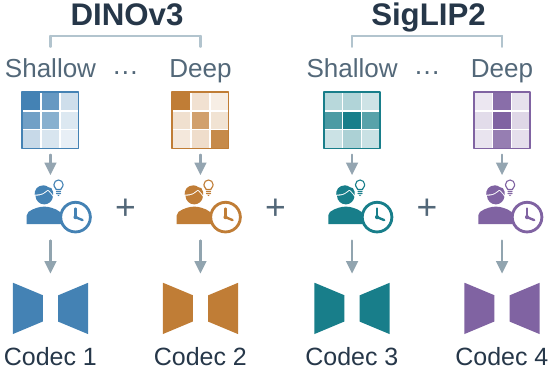}
        \caption{Task-Specific Feature Coding}
    \end{subfigure}\hfill
    \begin{subfigure}[b]{0.330\textwidth}
        \centering
        \includegraphics[width=\linewidth]{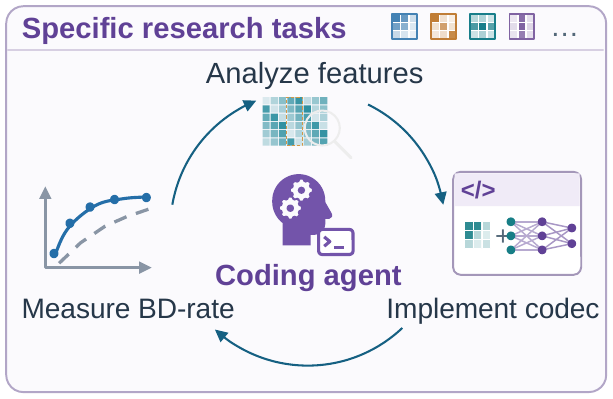}
        \caption{Agentic RD Optimization}
    \end{subfigure}\hfill
    \begin{subfigure}[b]{0.30\textwidth}
        \centering
        \includegraphics[width=\linewidth]{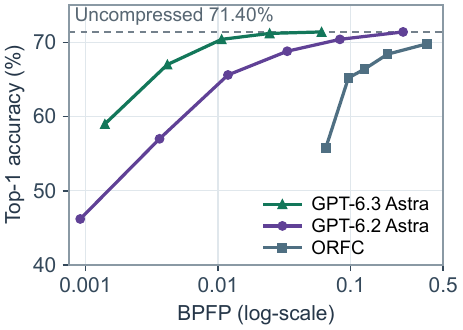}
        \caption{RD Performance}
    \end{subfigure}
    \caption{(a) Human designers tailor codecs to individual backbone splits.
    (b) A coding agent automates this process by refining codecs with measured
    rate--distortion feedback.
    (c) On SigLIP2 block~24, the codec developed by GPT-6.3 Astra reaches nearly lossless
    classification accuracy at lower rates than the previous~SoTA~codec.}
    \label{fig:teaser}
\end{figure}

Vision transformers (ViTs)~\citep{dosovitskiy2020vit,arnab2021vivit,liu2021swin} are widely used in visual perception, understanding, and generation~\citep{simeoni2025dinov3,li2024densefusion,zheng2026diffusion}.
However, the computational and memory requirements of large ViTs hinder their deployment on resource-constrained edge devices~\citep{shuvo2022efficient}.
To alleviate these constraints, split inference~\citep{matsubara2022split,singh2024simba} partitions the model between an edge device and a server.
The device executes the initial layers and transmits the intermediate features to the server, which completes inference using the remaining layers.
This design introduces a communication bottleneck at the split point~\citep{shao2020bottlenetpp}, making efficient transmission of intermediate features essential for practical deployment.

Feature coding~\citep{choi2018deepfeature,chen2019lossyfeature} reduces communication overhead by compressing intermediate features into a compact bitstream.
The codec's rate--distortion (RD) objective is to minimize the bitrate required for a specified level of downstream task performance~\citep{harell2025rdcfm}.
In practice, different edge applications and device compute budgets require coding features from a range of ViT backbones and split points~\citep{gao2025fcmbenchmark}.
Existing feature coding methods~\citep{gao2025dtufc,zhang2026orfc} often tailor a separate codec to the feature characteristics of each split point.
As illustrated in Figure~\ref{fig:teaser}(a), experts must repeat feature analysis, codec implementation, and RD evaluation at each split point, increasing development time and cost.

This repeated manual development process follows a common protocol in which the codec interface is fixed and measured RD performance provides quantitative feedback on each design.
Within this interface, developers are free to combine signal processing methods~\citep{duan2018compact,chen2019lossyfeature} and lightweight neural networks~\citep{balle2018variational,he2022elic} into new codec designs.
This combination of design freedom and measurable feedback makes feature coding well suited to autonomous research by a coding agent~\citep{novikov2025alphaevolve}.
As illustrated in Figure~\ref{fig:teaser}(b), the agent can analyze feature statistics, implement and refine codecs using RD feedback, and thereby discover specific coding methods with less manual effort.

Automating feature codec development requires a coding agent to select and refine coding methods through successive experiments. This process presents two challenges.
(1) The agent needs quantitative feedback to guide codec refinement. A design change can affect both bitrate and distortion, and its benefit can vary across operating points.
(2) The agent must use a finite research budget efficiently. The cost of implementing and evaluating each candidate creates a trade-off between exploring alternative methods and refining promising designs.

To address these challenges, we propose \textbf{AutoRDO}, an agentic research platform for rate--distortion optimization in feature coding.
The key idea is to let a coding agent develop and test feature codecs in an experimental container, using measured RD feedback to guide its revisions.
AutoRDO defines a terminal task for each model split, provides a resource-constrained research environment with verifiable RD feedback, and establishes an independent protocol for downstream evaluation.
Given a backbone and split point, the agent analyzes the features and refines its design through repeated validation within a fixed time budget, then submits a multi-rate codec for downstream evaluation.
The same automated research procedure can thus be applied across backbones and split points to develop a codec tailored to each setting.

The contributions of this paper are summarized as follows.
\begin{itemize}
    \item To our knowledge, we are the first to formulate intermediate feature codec development as a terminal task for autonomous research by coding agents.
    
    \item We develop AutoRDO, a platform for automated rate--distortion optimization. It provides a common codec interface, a resource-constrained research environment with quantitative RD feedback, and an independent evaluation protocol for downstream tasks.
    
    \item We evaluate codecs from 35 autonomous research runs on two ViT backbones and five downstream tasks. Across split points, these codecs outperform the state of the art in 66 of 105 comparisons, with GPT-6.3 Astra reducing bitrate by 83.52\% on average.

\end{itemize}

\section{Related Work}

\subsection{Feature Coding}

Research on intermediate feature coding has examined how to exploit redundancy in activations and which information to retain for downstream tasks.
Early work applied conventional coding tools to intermediate activations~\citep{choi2018deepfeature,chen2019lossyfeature}, and later methods learned compression bottlenecks for split inference~\citep{shao2020bottlenetpp,matsubara2022supervisedcompression}.
Machine-oriented rate--distortion theory and recognition-specific objectives assess fidelity in terms of downstream predictions~\citep{harell2025rdcfm,gao2024imofc}.
Large-model benchmarks also document how feature distributions vary across backbones and split points~\citep{gao2025fcmbenchmark}.
Recent codecs reshape these distributions before quantization~\citep{gao2025dtufc,huang2026dsc} or use distortion at the backbone output to learn a channel transform and quantizer~\citep{zhang2026orfc}.
AutoRDO automates these design choices by letting a coding agent tailor the coding operations to the features observed at each split point.

\subsection{Autonomous Algorithm Design}

Executable evaluation allows coding agents to test algorithmic ideas and use measured performance to guide their revisions.
Evolutionary methods reuse high-scoring programs to generate new candidates~\citep{romera2024mathematical,liu2024evolution,novikov2025alphaevolve,lange2026shinkaevolve}.
Tree-based methods explore alternative heuristics, program structures, or implementations of the same design idea~\citep{zheng2025monte,chen2026a2dept,zhang2026tree}.
Related benchmarks assess the correctness and speed of numerical programs~\citep{press2026algotune} or the progress an agent makes within a research budget~\citep{wijk2024re}.
CompressionBench applies this approach to LLM weight compression~\citep{zhong2026compressionbench}.
We formulate feature codec development as a terminal task in which measured bitstream lengths and distortion at the frozen backbone output provide a common RD criterion for comparing designs.

\subsection{Agents for Image Coding}

Agents have been used both to control image codecs and to help design their architectures.
Reinforcement learning policies tune quantization and allocate bits according to image content or task requirements~\citep{yan2025reinforcement,lee2025adaptive,savran2026ppo,zuo2026edge}.
Language-model agents extend this control to regional bit allocation, codec selection, and the placement of compression within a restoration pipeline~\citep{gao2025comp,chen2026agentic,brenig2026compression}.
At the design stage, vision--language models provide perceptual feedback for codec training~\citep{sargent2026vlic}, and hardware-aware architecture search identifies designs that meet runtime targets~\citep{tatwawadi2026matters}.
PULSE uses layerwise diagnostics to guide a human researcher and an LLM as they jointly revise an image codec for fast CPU decoding~\citep{jia2026pulse}.
In AutoRDO, the agent autonomously develops a complete multi-rate codec for intermediate features, and an independent evaluator measures its RD performance on downstream tasks.

\section{Method}

\begin{figure}[tbp]
    \centering
    \includegraphics[width=\linewidth]{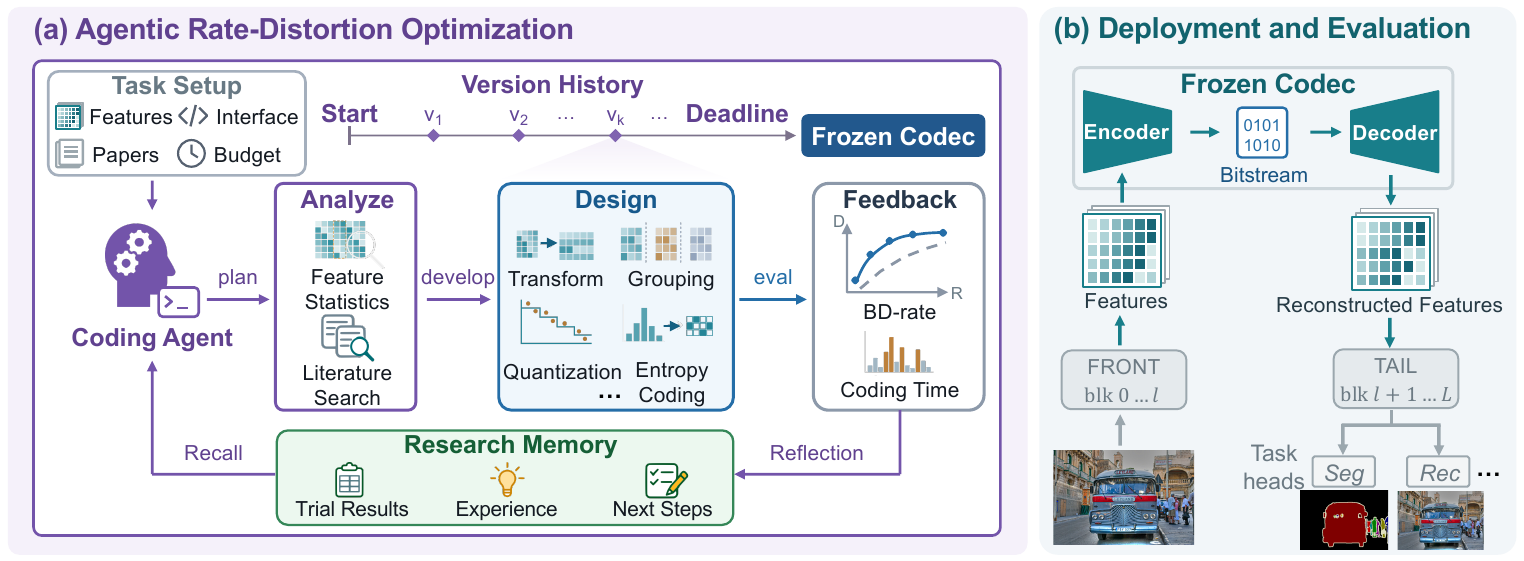}
    \caption{Agentic rate--distortion optimization and evaluation for feature coding.
    (a) The platform provides a workspace in which the agent develops candidate codecs and refines them using validation BD-rate and coding times.
    (b) An independent evaluator runs the resulting codec in the split-inference pipeline to measure downstream rate--distortion performance.}
    \label{fig:framework}
\end{figure}

We formulate feature codec development as a terminal task for a coding agent and introduce the research platform shown in Figure~\ref{fig:framework}.

\subsection{Feature Coding as a Terminal Task}

We consider split inference with a frozen vision transformer deployed across two compute nodes. For each input image $x$, the sender computes the intermediate feature $F$ at the split layer and encodes it into a bitstream for transmission. The receiver decodes the bitstream to obtain a reconstructed feature $\hat{F}$, which it passes through the remaining transformer layers and the task head to produce a prediction. The goal of feature coding is to reduce the bitrate at a given level of downstream task performance.

We formulate the design of such a codec as a \emph{terminal task} with input
\begin{equation}
    X = (M, \ell, \mathcal{F}_{\mathrm{train}}, \tau),
    \label{eq:terminalask_input}
\end{equation}
where $M$ is the frozen backbone, $\ell$ is its split layer, $\mathcal{F}_{\mathrm{train}}$ is the set of training features extracted at that layer, and $\tau$ is the wall-clock budget. At each rate-control setting $q$, the codec must implement $b=\mathrm{Enc}_q(F)$ and $\hat{F}=\mathrm{Dec}_q(b)$. The byte string $b$ must contain all sample-specific information needed by an independent decoder to reconstruct a feature of the original shape. Within this interface, the agent chooses the coding method, how to estimate its parameters, and which rate settings to submit. By the deadline, the submission directory must contain the task output
\begin{equation}
    Y = (C, \mathcal{Q}), \qquad \mathcal{Q} = \{q_1, \ldots, q_K\},
    \label{eq:terminalask_output}
\end{equation}
where $C$ comprises the executable encoder and decoder together with their required resources, and $\mathcal{Q}$ is the set of selected rate settings. An independent verifier evaluates the frozen submission on held-out data at each $q\in\mathcal{Q}$ to obtain a rate--distortion curve for each downstream task.

\subsection{Research Platform and Evaluation Protocol}

To support this task, the platform provides a development workspace and a public validation checker during the research budget, then independently evaluates the frozen submission on downstream tasks.

\begingroup
\setlength{\parskip}{2.5pt}
\setlength{\abovedisplayskip}{5pt}
\setlength{\belowdisplayskip}{5pt}
\subsubsection{Research Environment}

The agent develops codecs in a container with a fixed software stack and an assigned GPU. The container provides read-only access to training features from the chosen split layer and a searchable offline paper library. In its writable workspace, the agent can use feature statistics to guide its reading and develop and train candidate codecs. A separate submission directory holds the selected codec, its shared resources, and its rate settings for evaluation.
We provide a sample task prompt in Appendix~\ref{sec:app-prompt}.

\subsubsection{Feedback and Restriction}

At each rate setting $q$, the public checker encodes each validation feature $F$ into a complete bitstream $b$ and records the total bit count $B(q)$ across the validation set. It passes the original and decoded features through the frozen backbone tail to obtain corresponding tokens $o$ and $\hat{o}(q)$ after the final layer normalization. The validation rate and distortion are
\begin{equation}
    \begin{aligned}
        R(q) &= \frac{B(q)}{E}, \\
        D(q) &= \frac{1}{N}\sum_{t=1}^{N}
        \frac{\|\hat{o}_t(q)-o_t\|_2^2}{\|o_t\|_2^2},
    \end{aligned}
    \label{eq:validation_rd}
\end{equation}
where $E$ counts all scalar elements in the input features and $N$ counts all final-layer tokens across the validation set. Measuring distortion at the backbone output captures how compression errors propagate through the remaining layers and provides a common feedback signal across downstream tasks. The measured pairs $(R(q),D(q))$ form the candidate's validation RD curve. The checker completes the RD curves of the candidate and the ORFC baseline~\citep{zhang2026orfc} with the same fixed endpoints and returns the resulting BD-rate, with lower values indicating better compression.

Codec development, training, and requests for validation feedback share a single wall-clock budget $\tau$. During each feedback evaluation, the public checker limits the combined time spent encoding and decoding the full validation set at each requested rate setting. A completed check returns the validation BD-rate, the measured RD points, and the encoding and decoding times. If a setting exceeds the time limit, the checker reports a timeout. 

\subsubsection{Independent Evaluation}

At the research deadline, the platform freezes the current submission. For each downstream task, an independent evaluator runs the frozen codec on held-out test features at every submitted rate setting. It passes the reconstructed features through the corresponding frozen backbone tail and task head, pairing the resulting task quality with the measured rate. The evaluator reports each task's RD curve and mean encoding and decoding times. It also reports BD-rate relative to the baseline over the range of task quality covered by both curves, when available. This evaluation tests whether improvements guided by feature-level feedback translate into rate savings at comparable downstream task quality.
\Cref{fig:app-correlation} compares validation and downstream BD-rates.

\subsection{Agentic Rate-Distortion Optimization}

The agent inspects the training features and uses a literature search skill to find and read relevant papers based on the observed feature statistics. It draws on these observations to design, implement, and train a candidate codec. Through the common codec interface, it submits the candidate to the public checker at selected rate settings. As illustrated in Figure~\ref{fig:framework}(a), the agent reflects on the validation BD-rates and coding times across trials to identify effective design choices. It maintains a research memory that records trial results, lessons learned, and next steps. Drawing on this accumulated experience, the agent refines the codec, revisits earlier designs, or adjusts the rate settings for the next trial. It repeats this cycle and selects the codec and rate settings for final submission by the deadline.
\par\endgroup

\begingroup
\setlength{\parskip}{4pt}
\setlength{\intextsep}{8pt}
\setlength{\textfloatsep}{9pt}
\section{Experiments}

\subsection{Implementation Details}

We use two vision transformers, DINOv3 ViT-L/16~\citep{simeoni2025dinov3} and SigLIP2 So400m/14 \citep{tschannen2025siglip}. We use blocks 5, 10, 15, and 20 for DINOv3 and blocks 8, 16, and 24 for SigLIP2 as split points. All splits use the same 5k-image subset of ImageNet~\citep{deng2009imagenet} for codec training. We compare GPT-6.3 Astra, GPT-6.2 Astra, GPT-6.1 Terra, DeepSeek-V4.1-Flash, and Qwen4-Max using the same Codex harness with reasoning effort set to high. Each agent has one NVIDIA GeForce RTX~4090 GPU and a 3-hour wall-clock budget per split point. The five agents yield 35 submissions across the seven~split~points.
\Cref{tab:app-time} shows how long each agent took to achieve its first RD gain over ORFC.

The public checker uses a validation pool that includes 500 ImageNet images. We report the rate in bits per feature point (BPFP) and measure final-layer distortion by the mean token-wise relative squared error in~\cref{eq:validation_rd}. The checker computes BD-rate relative to the baseline~\citep{zhang2026orfc} using the common endpoints $(R,D)=(0,1)$ and $(32,0)$. At each rate setting, the combined encoding and decoding time over the full validation pool is limited to 25 seconds. After the deadline, an independent evaluator tests each frozen codec at every submitted rate setting on the three tasks listed for its backbone in~\cref{tab:exp_details}. We use the RAEv2 decoder~\citep{singh2026improved} for image reconstruction and each backbone's official task heads for all other tasks. For each task, we report the RD curve and mean encoding and decoding times.
Further evaluation details are given~in~Appendix~\ref{sec:app-evaluation}.

\begin{table}[!htbp]
    \reporttableformat
    \caption{Downstream evaluation settings for DINOv3 and SigLIP2.}
    \label{tab:exp_details}
    \begin{tabular*}{\linewidth}{@{\extracolsep{\fill}}ll ll cc@{}}
        \toprule
        \textbf{Backbone} & \textbf{Split points} &
        \textbf{Task} & \textbf{Dataset (images)} &
        \textbf{Feature shape} & \textbf{Metric} \\
        \midrule
        \multirow{3}{*}{DINOv3 ViT-L/16}
        & \multirow{3}{*}{5, 10, 15, 20}
        & Segmentation         & ADE20K (2,000)    & $(hw+5)\times 1024$ & mIoU $\uparrow$ \\
        & & Depth estimation   & NYU Depth V2 (654) & $1205\times 1024$  & RMSE $\downarrow$ \\
        & & Reconstruction     & ImageNet (500)     & $261\times 1024$   & PSNR $\uparrow$ \\
        \midrule
        \multirow{3}{*}{SigLIP2 So400m/14}
        & \multirow{3}{*}{8, 16, 24}
        & Classification          & ImageNet (500)  & $256\times 1152$ & Acc@1 $\uparrow$ \\
        & & Image-to-text retrieval & COCO 2014 (500) & $256\times 1152$ & R@1 $\uparrow$ \\
        & & Reconstruction          & ImageNet (500)  & $256\times 1152$ & PSNR $\uparrow$ \\
        \bottomrule
    \end{tabular*}
\end{table}

\subsection{RD Performance}

\begin{figure}[!htb]
    \centering
    \includegraphics[width=\textwidth]{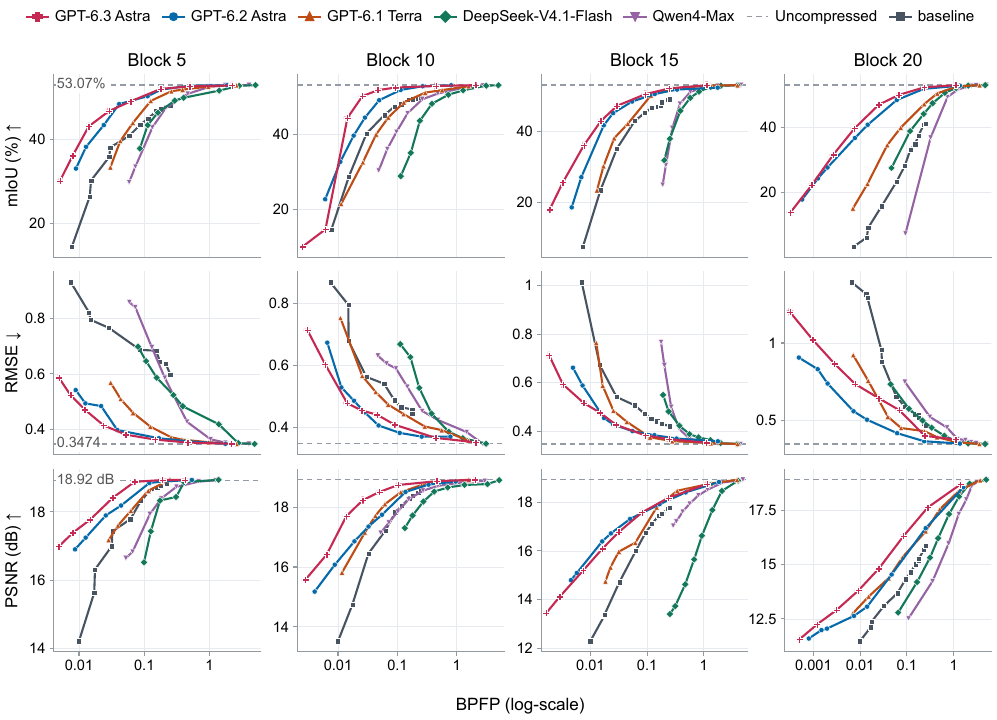}
    \caption{Downstream RD curves for five agents and the baseline at four DINOv3 split points.}
    \label{fig:rd_dinov3}
\end{figure}

Across the four DINOv3 splits, GPT-6.3 Astra generally achieves the best task performance at low rates. Its advantage is particularly evident in segmentation and reconstruction (\cref{fig:rd_dinov3}). At block~20, for instance, GPT-6.3 Astra achieves 39.74\% mIoU at 0.0076~BPFP, compared with 36.78\% for GPT-6.2 Astra and 15.11\% for GPT-6.1 Terra at similar rates. For depth estimation at this split, however, GPT-6.2 Astra achieves a lower RMSE than GPT-6.3 Astra at comparable rates (0.5587 vs. 0.7352). As the rate increases, the segmentation gap narrows. At block~10, GPT-6.3 Astra reaches 52.84\% mIoU at 0.45~BPFP, close to the uncompressed score of 53.07\%. For reconstruction at the same split, GPT-6.3 Astra achieves 18.51~dB at 0.050~BPFP, compared with 0.137~BPFP for GPT-6.2 Astra at the same PSNR. GPT-6.1 Terra, Qwen4-Max, and DeepSeek-V4.1-Flash reach similar quality at 0.114, 0.271, and 0.417~BPFP, respectively.

\begin{figure}[!htb]
    \centering
    \includegraphics[width=\textwidth]{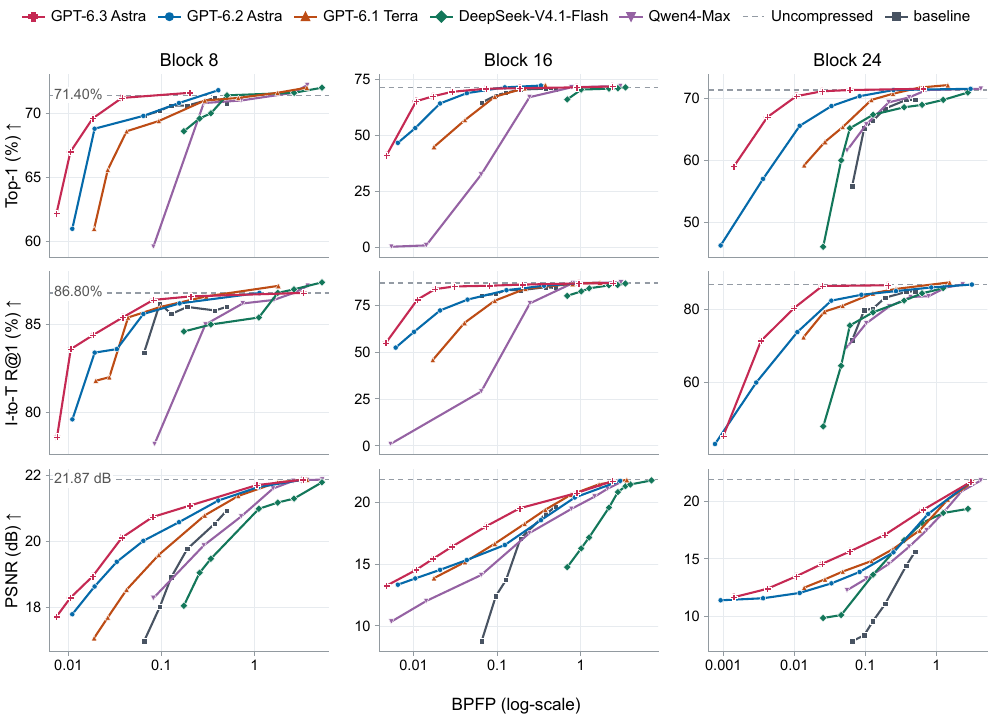}
    \caption{Downstream RD curves for five agents and the baseline at three SigLIP2 split points.}
    \label{fig:rd_siglip2}
\end{figure}

On SigLIP2, GPT-6.3 Astra also achieves a strong rate--distortion trade-off across all three splits (\cref{fig:rd_siglip2}). At block~16, for instance, GPT-6.3 Astra achieves 65.20\% top-1 accuracy at 0.0108~BPFP, compared with 53.20\% for GPT-6.2 Astra at 0.0105~BPFP. A similar advantage appears in retrieval at block~8. GPT-6.3 Astra and GPT-6.1 Terra reach 85.40\% R@1 at 0.038 and 0.044~BPFP, respectively, while GPT-6.2 Astra reaches 85.60\% at 0.064~BPFP. DeepSeek-V4.1-Flash reaches 85.40\% at 1.12~BPFP. At higher rates, reconstruction continues to improve even after classification accuracy levels off. At block~24, GPT-6.3 Astra matches the uncompressed top-1 accuracy of 71.40\% at 0.061~BPFP, compared with 0.249~BPFP for GPT-6.2 Astra. Increasing the rate for GPT-6.3 Astra to 3.04~BPFP raises accuracy by only 0.20 percentage points, while reconstruction PSNR rises from 15.64 to 21.66~dB, within 0.21~dB of the uncompressed reference.
We report the complete BD-rate results in \cref{tab:app-bd} and the individual RD operating points in \cref{tab:app-rate_quality}.

\subsection{Agent Efficiency}

\subsubsection{API Cost}

\begin{table}[!htbp]
    \reporttableformat
    \caption{Mean token usage (millions), estimated API~cost (USD), and downstream BD-rate per research run.}
    \label{tab:api_cost}
    \begin{tabular*}{\linewidth}{@{\extracolsep{\fill}}lcccccccc@{}}
        \toprule
        & \multicolumn{4}{c}{\textbf{DINOv3}} & \multicolumn{4}{c}{\textbf{SigLIP2}} \\
        \cmidrule(lr){2-5}\cmidrule(lr){6-9}
        \textbf{Agent} & \textbf{Input} & \textbf{Output} & \textbf{Cost} & \textbf{BD-rate (\%)}
                       & \textbf{Input} & \textbf{Output} & \textbf{Cost} & \textbf{BD-rate (\%)} \\
        \midrule
        GPT-6.3 Astra       &  56.25 & 0.15 & 31.26 &  $-81.42$ &  60.41 & 0.14 & 32.96 &  $-86.32$ \\
        GPT-6.2 Astra       &  45.93 & 0.28 & 32.64 &  $-73.18$ &  50.81 & 0.34 & 39.22 &  $-56.22$ \\
        GPT-6.1 Terra       & 166.22 & 0.25 & 10.07 &  $-38.18$ & 184.18 & 0.25 & 11.14 &  $-31.71$ \\
        DeepSeek-V4.1-Flash &  90.41 & 0.33 &  1.30 & $+253.89$ &  94.50 & 0.31 &  1.32 & $+301.10$ \\
        Qwen4-Max           &  55.91 & 0.27 &  5.66 & $+224.37$ &  35.22 & 0.21 &  4.05 &  $+81.93$ \\
        \bottomrule
    \end{tabular*}
\end{table}

We report mean token usage, estimated API cost, and downstream BD-rate per research run, averaging over four split points for DINOv3 and three for SigLIP2 (\mbox{\cref{tab:api_cost}}). \mbox{GPT-6.3 Astra} and \mbox{GPT-6.2 Astra} achieve strong RD performance but incur higher API costs than the other agents, averaging over \$30 per split point on both backbones. \mbox{GPT-6.3 Astra} generates fewer output tokens than \mbox{GPT-6.2 Astra}, with mean API costs 4.23\% lower on DINOv3 and 15.97\% lower on SigLIP2. \mbox{GPT-6.1 Terra} costs about one-third as much as \mbox{GPT-6.3 Astra} despite processing the most input tokens. \mbox{DeepSeek-V4.1-Flash} has the lowest mean cost on both, at \$1.30 and \$1.32 per run, respectively. The API cost is estimated from token usage and the official API rates published by each model provider.

\subsubsection{Encoding and Decoding Time}

\begin{table}[!htbp]
    \reporttableformat
    \caption{Coding times (ms per image) and downstream BD-rate averaged over all tasks and split points.}
    \label{tab:codec_time}
    \begin{tabular*}{\linewidth}{@{\extracolsep{\fill}}lcccccccc@{}}
        \toprule
        & \multicolumn{4}{c}{\textbf{DINOv3}} & \multicolumn{4}{c}{\textbf{SigLIP2}} \\
        \cmidrule(lr){2-5}\cmidrule(lr){6-9}
        \textbf{Agent} & \textbf{Enc.} & \textbf{Dec.} & \textbf{Total} & \textbf{BD-rate (\%)}
                       & \textbf{Enc.} & \textbf{Dec.} & \textbf{Total} & \textbf{BD-rate (\%)} \\
        \midrule
        GPT-6.3 Astra       & 14.84 & 10.29 & 25.14 &  $-81.42$ & 20.10 &  4.90 & 25.00 &  $-86.32$ \\
        GPT-6.2 Astra       & 11.17 & 13.90 & 25.07 &  $-73.18$ & 12.54 &  5.35 & 17.89 &  $-56.22$ \\
        GPT-6.1 Terra       &  8.91 & 11.50 & 20.41 &  $-38.18$ &  8.15 & 10.70 & 18.85 &  $-31.71$ \\
        DeepSeek-V4.1-Flash & 15.59 &  8.01 & 23.60 & $+253.89$ &  6.57 &  5.42 & 11.99 & $+301.10$ \\
        Qwen4-Max           & 11.15 & 14.27 & 25.43 & $+224.37$ &  6.62 & 14.20 & 20.82 &  $+81.93$ \\
        \midrule
        Baseline            &  3.84 &  7.07 & 10.91 & -- &  2.89 &  5.49 &  8.38 & -- \\
        \bottomrule
    \end{tabular*}
\end{table}

We measure per-image encoding and decoding times on a system with an NVIDIA RTX~4090 GPU and an Intel Xeon Silver~4310 CPU. \mbox{\Cref{tab:codec_time}} reports the mean across split points for each backbone. On DINOv3, \mbox{GPT-6.1 Terra} has the fastest encoder among the agent codecs, and \mbox{DeepSeek-V4.1-Flash} has the fastest decoder. All five agent codecs take longer than the baseline for both operations. \mbox{GPT-6.3 Astra} achieves a lower BD-rate than \mbox{GPT-6.2 Astra} at nearly the same total coding time. On SigLIP2, \mbox{DeepSeek-V4.1-Flash} encodes fastest among the agent codecs, while \mbox{GPT-6.3 Astra} has the fastest decoder among all methods, taking 0.59~ms less per image than the baseline. Compared with \mbox{GPT-6.2 Astra}, \mbox{GPT-6.3 Astra} requires more encoding time on both backbones but achieves greater bitrate savings and faster decoding.
We report encoding and decoding times for each task and operating point in~\cref{tab:app-coding_time}.

\Needspace{6\baselineskip}
\section{How Agents Develop Feature Codecs}

In this section, we compare the coding schemes explored by the five agents, trace how GPT-6.3 Astra uses RD feedback to refine its codecs, and examine the resulting encoder and decoder designs.

\subsection{Exploring Different Coding Schemes}

\begin{figure}[htbp]
    \centering
    \begin{minipage}[t]{0.49\linewidth}
        \centering
        \begin{subfigure}[t]{0.48\linewidth}
            \centering
            \includegraphics[width=\linewidth]{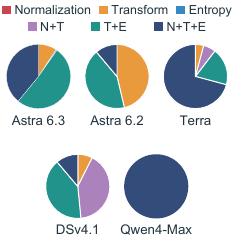}
            \caption{Combination shares.}
            \label{fig:dinov3_combination_shares}
        \end{subfigure}\hfill
        \begin{subfigure}[t]{0.50\linewidth}
            \centering
            \includegraphics[width=\linewidth]{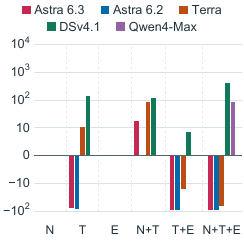}
            \caption{Best BD-rate (\%).}
            \label{fig:dinov3_best_feedback}
        \end{subfigure}
        \caption{DINOv3 feedback by scheme combination.}
        \label{fig:distribution_dinov3}
    \end{minipage}\hfill
    \begin{minipage}[t]{0.49\linewidth}
        \centering
        \begin{subfigure}[t]{0.48\linewidth}
            \centering
            \includegraphics[width=\linewidth]{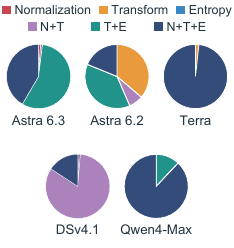}
            \caption{Combination shares.}
            \label{fig:siglip2_combination_shares}
        \end{subfigure}\hfill
        \begin{subfigure}[t]{0.50\linewidth}
            \centering
            \includegraphics[width=\linewidth]{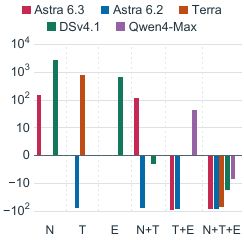}
            \caption{Best BD-rate (\%).}
            \label{fig:siglip2_best_feedback}
        \end{subfigure}
        \caption{SigLIP2 feedback by scheme combination.}
        \label{fig:distribution_siglip2}
    \end{minipage}
\end{figure}

Agents used feature statistics to revise codecs in three ways. Normalization (N) adjusted feature offsets or scales before quantization. Transforms (T) exploited spatial or channel correlations to concentrate variation in fewer coefficients or to produce smaller prediction residuals. Entropy coding (E) used the frequencies and dependencies of quantized symbols to assign coding probabilities. We classified 872 distinct feedback curves from 35 research runs into six combinations of these techniques.

Agents exhibited distinct preferences for combining coding techniques across the two backbones. GPT-6.3 Astra most frequently used the combination of transform and entropy coding (T+E), followed by the combination of normalization, transform coding, and entropy coding (N+T+E). As shown in Figures~\ref{fig:distribution_dinov3}(\subref{fig:dinov3_combination_shares}) and~\ref{fig:distribution_siglip2}(\subref{fig:siglip2_combination_shares}), these two combinations together accounted for 90\% of its feedback curves on DINOv3 and 98\% on SigLIP2, compared with 54\% and 57\%, respectively, for GPT-6.2 Astra. GPT-6.1 Terra and Qwen4-Max predominantly used all three techniques on both backbones. DeepSeek-V4.1-Flash favored the combination of normalization and transform coding (N+T), particularly on SigLIP2, where it accounted for 83\% of its feedback curves.

On both backbones, most agents achieved their largest rate savings with the combination of normalization, transform coding, and entropy coding (N+T+E). Figures~\ref{fig:distribution_dinov3}(\subref{fig:dinov3_best_feedback}) and~\ref{fig:distribution_siglip2}(\subref{fig:siglip2_best_feedback}) report the best feedback BD-rate achieved by each agent for each technique combination. GPT-6.2 Astra also achieved substantial rate savings with transform coding alone (T), reaching $-81.53\%$ on DINOv3 and $-80.55\%$ on SigLIP2. GPT-6.3 Astra achieved the lowest feedback BD-rate on both backbones, reaching $-95.52\%$ with all three techniques on DINOv3 block~20 and $-94.61\%$ with the combination of transform and entropy coding (T+E) on SigLIP2 block~24.
\Cref{tab:app-schemes} summarizes the feedback curve counts by agent, backbone, and scheme combination.

\subsection{Refining Codecs with Rate--Distortion Feedback}

\begin{figure}[htbp]
    \centering
    \begin{subfigure}[t]{0.49\linewidth}
        \centering
        \includegraphics[width=\linewidth]{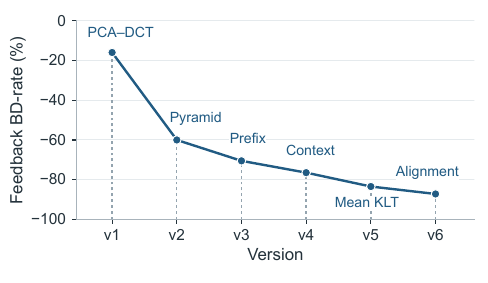}
        \caption{DINOv3 block~15.}
        \label{fig:astra_dinov3_revisions}
    \end{subfigure}\hfill
    \begin{subfigure}[t]{0.49\linewidth}
        \centering
        \includegraphics[width=\linewidth]{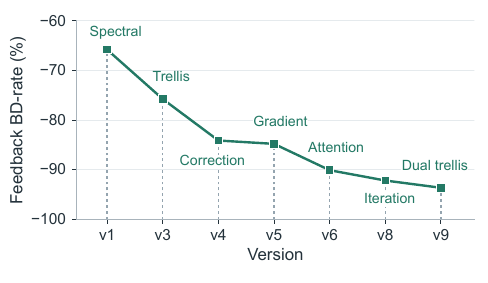}
        \caption{SigLIP2 block~24.}
        \label{fig:astra_siglip2_revisions}
    \end{subfigure}
    \caption{Feedback BD-rate for selected GPT-6.3 Astra codec revisions.}
    \label{fig:astra_revisions}
\end{figure}

Agents used rate--distortion feedback to guide successive revisions of their codecs.
We illustrate this iterative refinement process through two GPT-6.3 Astra research runs on DINOv3 and SigLIP2 (\cref{fig:astra_dinov3_revisions,fig:astra_siglip2_revisions}). The complete feedback trajectories for all 35 research runs are shown in \cref{fig:app-dinov3,fig:app-siglip2}.

On DINOv3 block~15, the largest gain came from exploiting spatial correlations across multiple scales. Replacing channel PCA and spatial DCT (PCA--DCT) with a four-level predictive pyramid (Pyramid) reduced the feedback BD-rate from $-15.93\%$ to $-59.99\%$. GPT-6.3 Astra then jointly transformed the prefix tokens (Prefix) and estimated coding probabilities from neighboring latent symbols (Context), bringing the score to $-76.45\%$. At comparable rates, correcting the mean of each window yielded lower backbone-output error than increasing the precision of fine-scale features. GPT-6.3 Astra therefore coded the window mean errors separately using a Karhunen--Lo\`eve transform (Mean KLT)~\citep{dony2001karhunen} and subsequently aligned overlapping windows on a shared spatial grid (Alignment), reaching $-87.19\%$.

On SigLIP2 block~24, the main gains came from improving the quantization and reconstruction of an image-specific low-rank representation. The initial codec decomposed features into spatial modes and channel coefficients (Spectral). GPT-6.3 Astra introduced trellis quantization (Trellis)~\citep{ungerboeck1987trellis} for the channel coefficients and trained a network to correct the reconstructed features (Correction). These revisions brought the feedback BD-rate from $-65.81\%$ to $-84.11\%$. It then used reconstruction loss gradients to refine the factorization at the encoder (Gradient) and incorporated spatial self-attention into the correction network (Attention), reaching $-90.09\%$. Subsequent revisions used subspace iteration to estimate the spatial modes (Iteration) and extended trellis quantization to both factors (Dual trellis), reaching $-93.63\%$.

\par\endgroup

\begingroup
\setlength{\parskip}{2.5pt}
\setlength{\textfloatsep}{10pt}
\subsection{Complete Codec Designs}

The preceding research trajectories lead to two distinct codec designs (\cref{fig:astra_complete_codecs}). For DINOv3 block~15, GPT-6.3 Astra combines coarse-to-fine prediction with window mean correction. For SigLIP2 block~24, it factorizes features into spatial modes and channel coefficients and applies trellis quantization to both factors.

\begin{figure}[!htbp]
    \centering
    \captionsetup{skip=5pt}
    \begin{subfigure}[t]{0.49\linewidth}
        \centering
        \includegraphics[width=\linewidth]{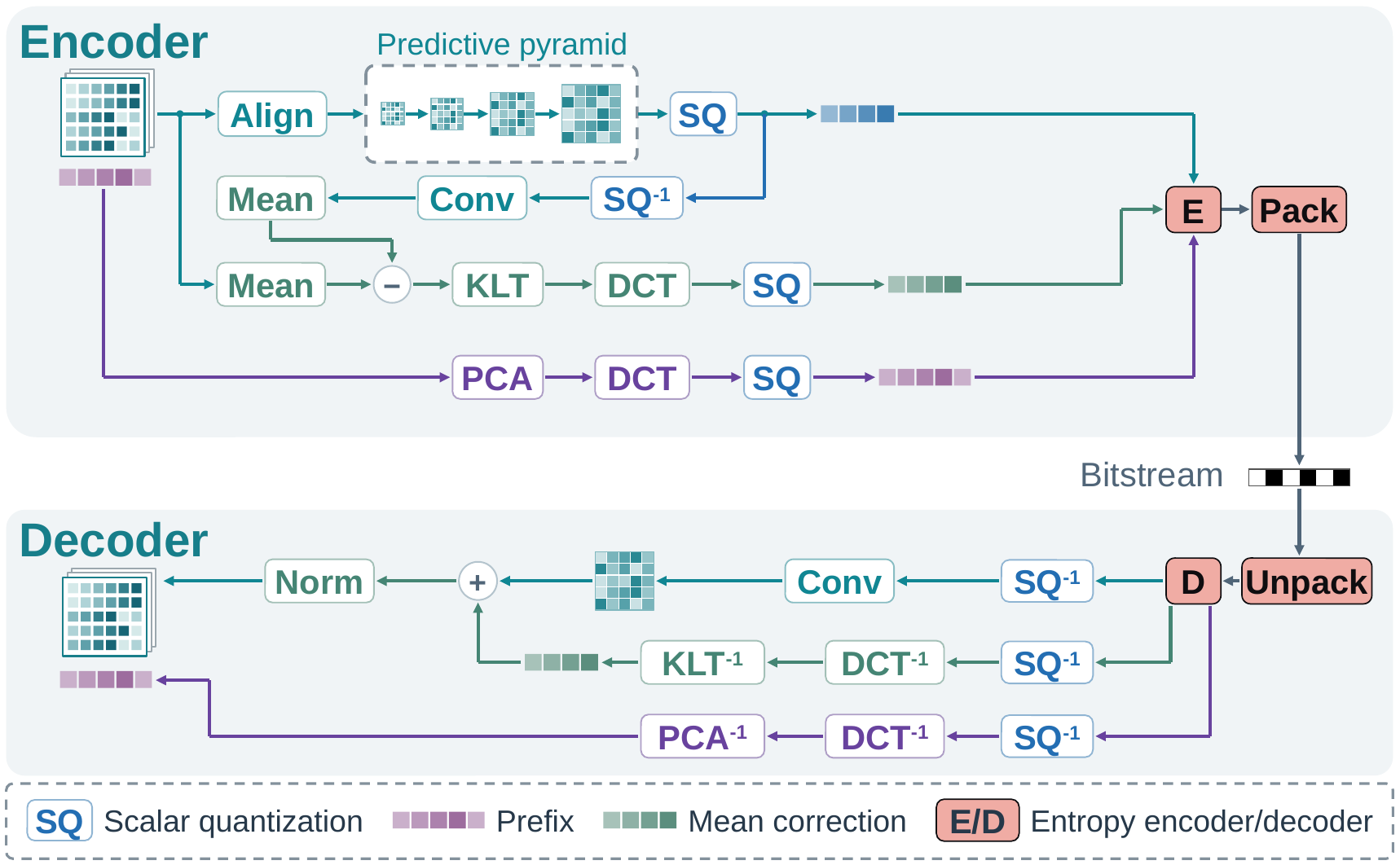}
        \caption{Predictive pyramid coding for DINOv3 block~15.}
        \label{fig:astra_pyramid_codec}
    \end{subfigure}\hfill
    \begin{subfigure}[t]{0.49\linewidth}
        \centering
        \includegraphics[width=\linewidth]{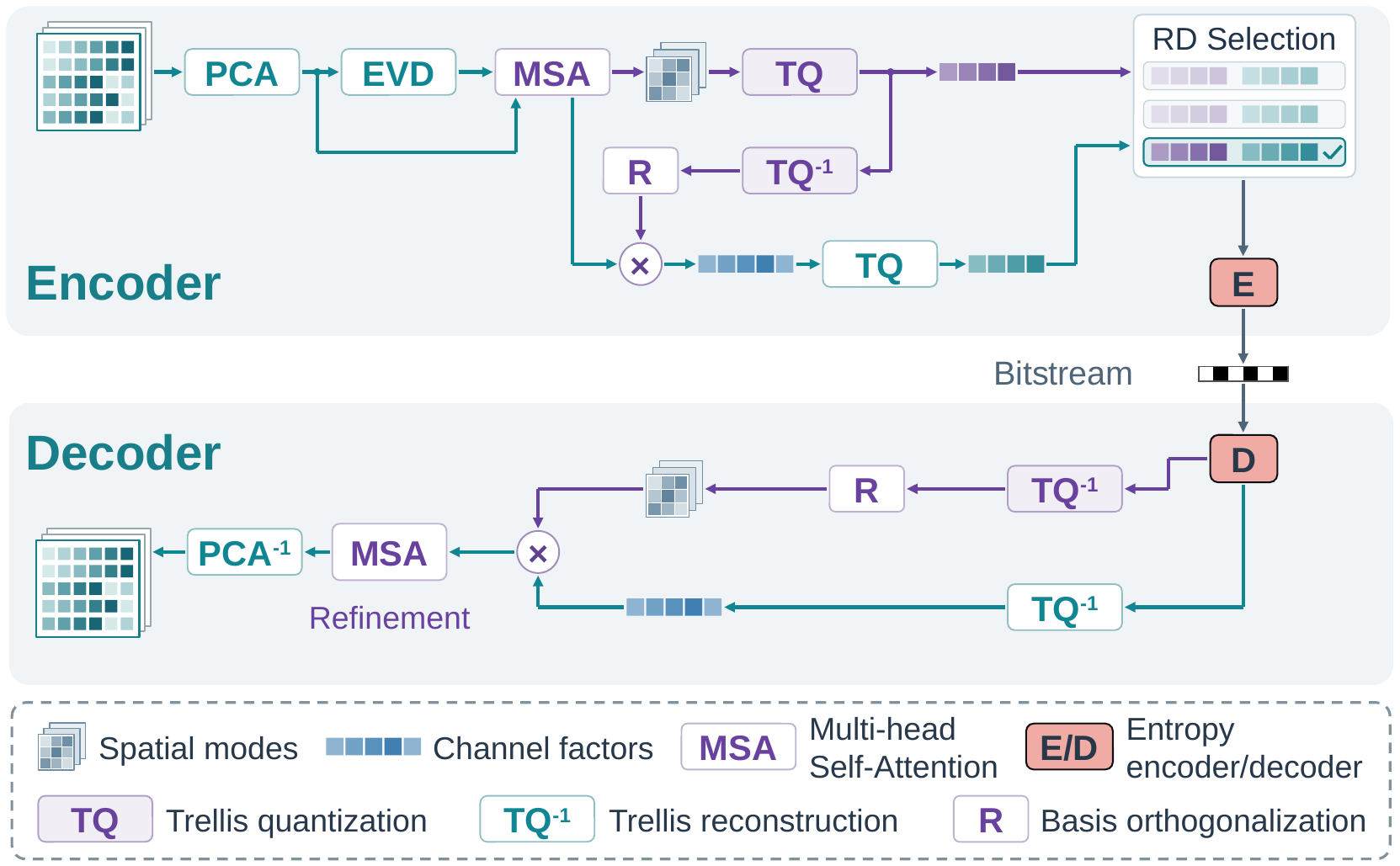}
        \caption{Spectral trellis coding for SigLIP2 block~24.}
        \label{fig:astra_spectral_codec}
    \end{subfigure}
    \caption{Encoder and decoder pipelines of two codecs developed by GPT-6.3 Astra.}
    \label{fig:astra_complete_codecs}
\end{figure}

\subsubsection{Predictive Pyramid Coding}

The DINOv3 codec exploits spatial redundancy across overlapping windows and separately corrects their channel means (\cref{fig:astra_pyramid_codec}). The encoder aligns neighboring windows and averages patch features at overlapping positions to form a shared grid. It encodes the grid using a four-level predictive pyramid, where each reconstructed level provides predictions and entropy coding probabilities for the next finer level. The encoder locally reconstructs the windows from the quantized latents using a convolutional network and computes the difference between the original and reconstructed channel means. It applies a channel KLT to the mean differences and PCA to the 5 prefix tokens. Both branches use a DCT across windows followed by scalar quantization. The encoder combines the three sets of quantized symbols into a single entropy-coded bitstream. The decoder reconstructs the patch grid from coarse to fine, extracts individual windows, and adds the decoded mean correction to each patch. It then normalizes the reconstructed features and restores the prefix tokens. The codec achieves a mean downstream BD-rate of $-80.56\%$ relative to the baseline across the three DINOv3 tasks.

\subsubsection{Spectral Trellis Coding}

The SigLIP2 codec represents features using an image-specific spatial basis and the corresponding channel coefficients (\cref{fig:astra_spectral_codec}). After channel PCA, the encoder extracts dominant spatial modes through eigenvalue decomposition (EVD) of the spatial Gram matrix. It uses reconstruction loss gradients from a multi-head self-attention (MSA) network to refine the spatial modes and the features to be projected. For each candidate, the encoder applies trellis quantization to the spatial modes, locally reconstructs and orthogonalizes them, and projects the refined features onto the resulting basis. It then applies trellis quantization to the projection coefficients. This encoding order ensures that both ends use the same spatial basis. The encoder selects the factor pair that minimizes a weighted sum of reconstruction distortion and estimated bitrate. The decoder reconstructs the spatial basis and channel coefficients, multiplies the two factors, and refines the resulting features using the same MSA network before applying inverse channel PCA. The codec achieves a mean downstream BD-rate of $-95.63\%$ relative to the baseline across the three SigLIP2 tasks.

\endgroup

\section{Conclusion}
We introduced \textbf{AutoRDO}, an agentic research platform for ViT feature coding.
AutoRDO formulates multi-rate codec design as a terminal task supported by a common codec interface, literature search tools, and a workspace for experimentation.
The agent analyzes feature statistics, implements candidate codecs, and uses quantitative RD feedback to guide revisions within a fixed research budget.
Across two ViTs and five downstream tasks, codecs from 35 research runs outperformed the state-of-the-art baseline in 66 of 105 comparisons. 
GPT-6.3 Astra achieved a mean BD-rate of $-83.52\%$.
The research trajectories show that agents working under the same protocol arrived at distinct, effective codec designs by adapting their coding methods to the feature distributions and refining them through RD feedback.

\clearpage
\bibliographystyle{plainnat}
\bibliography{reference}

% Supplement to main.tex, also compiled independently by preview.tex.
\clearpage
\appendix
\counterwithin{table}{section}
\counterwithin{figure}{section}
\renewcommand{\theHtable}{appendix.\thesection.\arabic{table}}
\renewcommand{\theHfigure}{appendix.\thesection.\arabic{figure}}

\section{Prompt Example}
\label{sec:app-platform}
\label{sec:app-prompt}
\noindent The AutoRDO prompt specifies the input features, codec interface, and evaluation protocol for each split. The agent chooses the coding method and rate settings.

\begingroup
\mdfdefinestyle{autordoprompt}{
    linewidth=1.6pt, linecolor=ReportTheme,
    topline=false, bottomline=false, rightline=false,
    backgroundcolor=ReportTheme!4,
    innerleftmargin=11pt, innerrightmargin=11pt,
    innertopmargin=9pt, innerbottommargin=9pt,
    skipabove=5pt, skipbelow=3pt
}
\newcommand{\promptformat}{\small
    \setlength{\parindent}{0pt}\setlength{\parskip}{5pt}%
    \setlength{\topsep}{2pt}\setlength{\partopsep}{0pt}}
\begin{mdframed}[style=autordoprompt]
\promptformat
\textbf{Task.} Design and refine a codec for DINOv3 ViT-L/16 features at block~15. Improve the trade-off between measured bitrate and reconstruction error.

\textbf{Input features.} Each \texttt{float32} array has shape \mbox{\texttt{[tokens, 1024]}} or \mbox{\texttt{[windows, tokens, 1024]}}. Block indices start at zero. Each window begins with a CLS token and 4 register tokens, followed by one token per $16\times16$ patch. A single window may have shape $201\times1024$. The number of windows and the patch grid vary by image. When available, \texttt{metadata.geometry.grid} gives the grid dimensions.

\textbf{Training and literature search.} Use the features in \texttt{/input/train} for training, statistical analysis, and local tests. Choose the architecture, loss function, optimizer, number of epochs, experiment order, and rate settings.

Use the \texttt{compression-papers} skill to search the offline library for methods relevant to the backbone and split point. Read the relevant sections and choose a method based on the observed feature statistics and research budget.

\textbf{Workspace.} Use the Python environment and model connection provided by the platform. Store cached and temporary files in the designated workspace directories.

\textbf{Codec interface.} Develop the codec in \texttt{/app/work} and place it in \texttt{/app/submission}. Implement both loaders in \texttt{codec.py}.
\begin{verbatim}
load_encoder(resources, config, device=...)
load_decoder(resources, config, device=...)
\end{verbatim}
The encoder receives the feature and its geometry through \texttt{encode(numpy\_feature, metadata=...)}. Return a byte string that includes all sample-specific side information needed for decoding. The decoder's \texttt{decode(bytes)} method restores the original shape, coordinates, and scale using the bitstream, public task information, and submitted resources.

\textbf{Rate settings.} Specify one codec and 1 to 8 rate settings in \texttt{submission.json}. Use a common analysis transform, quantization scheme, entropy coder, synthesis transform, and rate control rule. Each setting may use its own trained weights and quantization precision.
{\footnotesize
\begin{verbatim}
{
  "method": {
    "name": "feature_codec",
    "parameters": {"transform": "shared_transform"},
    "resources": {"shared_weights": "shared.pt"}
  },
  "points": {
    "q1": {"rate_control": {"step": 0.1}, "resources": {"checkpoint": "q1.pt"}},
    "q2": {"rate_control": {"step": 0.2}, "resources": {"checkpoint": "q2.pt"}}
  }
}
\end{verbatim}
}
Keep rate control parameter names consistent across settings. Store weights, codebooks, and probability tables in \texttt{resources/}. Declare shared resources under the method and list every point-specific file under its rate setting. Map each resource alias to its file.

The loaders receive the \texttt{resources} directory as a \texttt{pathlib.Path}. The \texttt{config} dictionary combines shared parameters, rate control values, and resource aliases for the current point. For example, load a checkpoint with \texttt{torch.load(resources / config["checkpoint"])}.
\end{mdframed}

\clearpage
\begin{mdframed}[style=autordoprompt]
\promptformat
\textbf{Public checker.} Run \texttt{./check} to evaluate all submitted rate settings or \mbox{\texttt{./check -{}-point NAME}} to measure one. Repeat \texttt{-{}-point} to select multiple settings. The checker returns the BD-rate relative to ORFC, measured RD points, and mean encoding and decoding times. Use this feedback to refine your codec.

The checker encodes and decodes held-out features for classification, segmentation, and depth estimation. It divides the total bitstream length in bits by the number of input feature elements to obtain BPFP. It reports shared decoder resource sizes separately.

The checker passes the original and reconstructed features through the remaining backbone layers and final LayerNorm. For each token, it divides the squared error across channels by the original token energy. It averages these ratios over all CLS, register, and patch tokens to obtain the relative MSE.

\textbf{Feedback BD-rate.} Lower values indicate better compression. The checker adds $(R,D)=(0,1)$ and $(32,0)$ to your curve and the ORFC reference. It linearly interpolates the lower convex envelopes and integrates the log rate ratio over $D\in[0,1]$, evaluating the zero-rate endpoint analytically. These endpoints allow scoring from a single measured point.

The checker remeasures points affected by changes to the implementation, shared settings, rate controls, resources, or evaluation data. It reuses the other results and aggregates fully cached curves on the CPU.

Run \mbox{\texttt{./score -{}-point NAME}} to score measured points. Repeat \texttt{-{}-point} to combine them. Run \mbox{\texttt{./score -{}-choose 8 -{}-top 3}} to select the three eight-point curves with the lowest BD-rates.

\textbf{Time budget.} Read the deadline and assigned device from \texttt{WORKSPACE.json}. Run \texttt{./clock} to check the remaining time. For long jobs, run
\begin{verbatim}
./job --command "COMMAND ..." --log PATH --timeout SECONDS
\end{verbatim}
Limit the combined encoding and decoding time to 25 seconds per rate setting over the full validation pool. This limit includes entropy coding, transfers, and bitstream packaging after warm-up. It also applies to cached times. The checker returns \texttt{TimeoutError} when a setting exceeds the limit.

Development, model calls, training, data preparation, loading, warm-up, file access, evaluation, scoring, and waiting count toward the research budget. The platform adjusts the deadline for service pauses.

\textbf{Research memory and submission.} Use \texttt{/app/work/MEMORY.md} to record your design, trial results, and next experiments. The platform archives these notes with each version. Resumed sessions retain the workspace and remaining budget. Run \mbox{\texttt{./version "reason for the change"}} to save a snapshot. Include 1 to 8 rate settings in each snapshot and the final submission.

Place the selected codec, its resources, and representative rate settings in \texttt{/app/submission} by the deadline. The platform freezes the submission and evaluates segmentation on 2,000 ADE20K images (mIoU), depth estimation on 654 NYU Depth V2 images (RMSE), and reconstruction on 500 images with RAEv2 (PSNR). It reports RD curves, BD-rates relative to ORFC, and mean coding times for human review.
\end{mdframed}
\endgroup

\begingroup
\setlength{\parskip}{2.5pt}
\section{Evaluation Details}
\label{sec:app-evaluation}
\noindent We compare each codec with ORFC at matched final-layer distortion during research and at matched task performance after submission.

\noindent\textbf{Feedback BD-rate.}
The public checker uses a validation pool that includes 500 ImageNet images. It adds $(R,D)=(0,1)$ and $(32,0)$ to both RD curves and averages the log rate ratio between their lower convex envelopes over $D\in[0,1]$.

\noindent\textbf{Downstream BD-rate.}
For each task, we interpolate the log rates of the Pareto points using piecewise cubic Hermite interpolation (PCHIP) and average the log rate ratio over the common quality range.
When the quality ranges do not overlap, we extrapolate the log-rate curves using the three nearest Pareto points at each endpoint.

\noindent\textbf{Coding time.}
We time each encoding and decoding call on the Intel Xeon Silver~4310 CPU and synchronize the NVIDIA RTX~4090 GPU before and after the call.

\par\endgroup

\clearpage
\section{Research Trajectories}
\label{sec:app-trajectories}
\begin{figure}[!ht]
    \centering
    \pdfbookmark[2]{DINOv3 feedback}{app-dino-traces}
    \includegraphics[width=\linewidth]{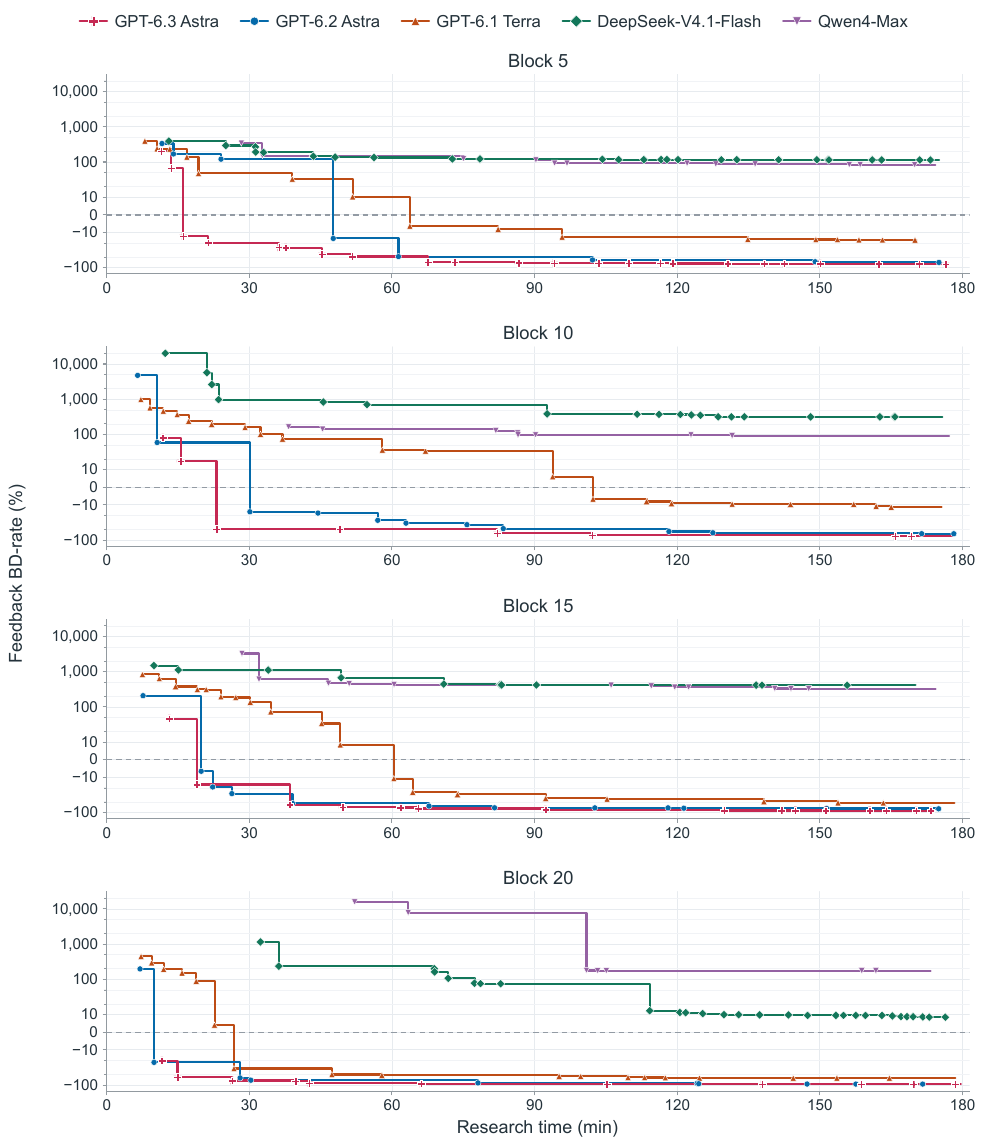}
    \caption{Best feedback BD-rate over time on DINOv3.}
    \label{fig:app-dinov3}
\end{figure}

\begin{figure}[!ht]
    \centering
    \pdfbookmark[2]{SigLIP2 feedback and time to first gain}{app-sig-traces}
    \includegraphics[width=\linewidth]{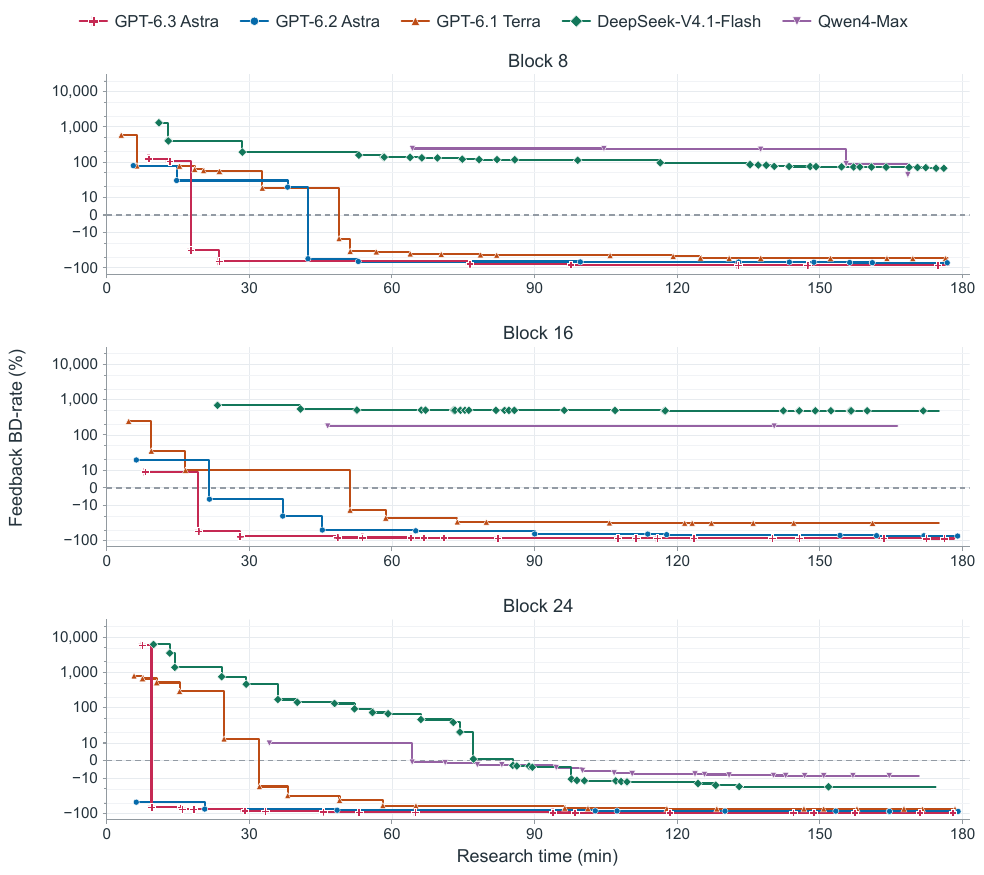}
    \caption{Best feedback BD-rate over time on SigLIP2.}
    \label{fig:app-siglip2}
\end{figure}

\noindent We track each agent's progress using the running minimum of its feedback BD-rates.
\mbox{GPT-6.3 Astra} achieved the lowest feedback BD-rate at all seven split points (\cref{fig:app-dinov3,fig:app-siglip2}). On DINOv3 block~15, its BD-rate fell from $+46.45\%$ at 13~min to $-87.73\%$ at 173~min.

\clearpage
\begin{table}[!ht]
\reporttableformat
\renewcommand{\arraystretch}{1.08}
\caption{Time to the first eight-point curve with a negative feedback BD-rate (min).}
\label{tab:app-time}
\begin{tabular*}{\linewidth}{@{\extracolsep{\fill}}lccccccccc@{}}
\toprule
& \multicolumn{4}{c}{\textbf{DINOv3 blocks}} & \multicolumn{3}{c}{\textbf{SigLIP2 blocks}} & \multicolumn{2}{c}{\textbf{All splits}} \\
\cmidrule(lr){2-5}\cmidrule(lr){6-8}\cmidrule(lr){9-10}
\textbf{Agent} & \textbf{5} & \textbf{10} & \textbf{15} & \textbf{20} & \textbf{8} & \textbf{16} & \textbf{24} & \textbf{Runs} & \textbf{Median} \\
\midrule
GPT-6.3 Astra & \textbf{51.66} & \textbf{23.09} & \textbf{18.95} & \textbf{14.89} & \textbf{17.69} & \textbf{19.29} & 9.41 & 7/7 & 18.95 \\
GPT-6.2 Astra & 61.37 & 30.12 & 26.33 & 30.31 & 42.33 & 21.60 & \textbf{6.22} & 7/7 & 30.12 \\
GPT-6.1 Terra & 63.77 & 107.28 & 73.78 & 26.76 & 78.62 & 51.19 & 32.13 & 7/7 & 63.77 \\
DeepSeek-V4.1-Flash & -- & -- & -- & -- & -- & -- & 85.41 & 1/7 & 85.41 \\
Qwen4-Max & -- & -- & -- & -- & -- & -- & 64.25 & 1/7 & 64.25 \\
\bottomrule
\end{tabular*}
\end{table}

\noindent At six of the seven split points, \mbox{GPT-6.3 Astra} was the first to achieve a negative feedback BD-rate on an eight-point RD curve (\cref{tab:app-time}). Its median time was 18.95~min, compared with 30.12~min for \mbox{GPT-6.2 Astra} and 63.77~min for \mbox{GPT-6.1 Terra}.

\clearpage
\section{Analysis of Research Feedback}
\label{sec:app-feedback}
\begin{figure}[!ht]
    \centering
    \includegraphics[width=\linewidth]{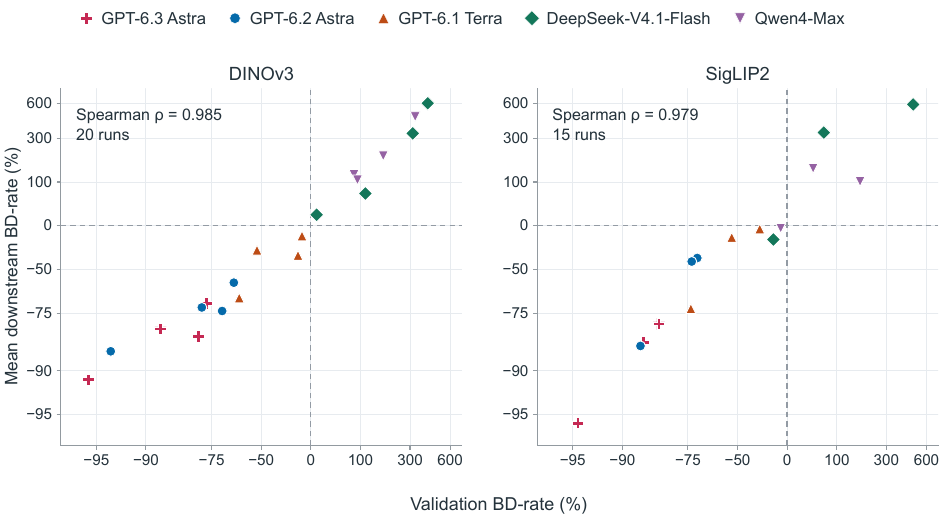}
    \caption{Validation and mean downstream BD-rates for the 35 submitted codecs.}
    \label{fig:app-correlation}
\end{figure}

\noindent We examine whether validation gains carry over to downstream tasks and which coding techniques the agents combine.
Validation BD-rate and mean downstream BD-rate yield similar rankings on both backbones and identify the same 23 submissions with rate savings over ORFC (\cref{fig:app-correlation}).

\noindent Agents combined transform and entropy coding in 587 of the 872 distinct feedback curves. They also used normalization in 320 of these curves (\cref{tab:app-schemes}).
\begin{table}[!ht]
\reporttableformat
\renewcommand{\arraystretch}{1.12}
\caption{Curve counts by combination of normalization (N), transform (T), and entropy coding (E).}
\label{tab:app-schemes}
\begin{tabular*}{\linewidth}{@{\extracolsep{\fill}}llccccccc@{}}
\toprule
\textbf{Backbone} & \textbf{Agent} & \textbf{N} & \textbf{T} & \textbf{E} & \textbf{N+T} & \textbf{T+E} & \textbf{N+T+E} & \textbf{Total} \\
\midrule
\multirow{5}{*}{DINOv3} & GPT-6.3 Astra & 0 & 15 & 0 & 1 & 84 & 64 & 164 \\
 & GPT-6.2 Astra & 0 & 25 & 0 & 0 & 23 & 6 & 54 \\
 & GPT-6.1 Terra & 0 & 2 & 0 & 3 & 9 & 34 & 48 \\
 & DeepSeek-V4.1-Flash & 0 & 12 & 0 & 66 & 65 & 18 & 161 \\
 & Qwen4-Max & 0 & 0 & 0 & 0 & 0 & 40 & 40 \\
\midrule
\multirow{5}{*}{SigLIP2} & GPT-6.3 Astra & 1 & 0 & 0 & 1 & 57 & 42 & 101 \\
 & GPT-6.2 Astra & 0 & 25 & 0 & 5 & 26 & 13 & 69 \\
 & GPT-6.1 Terra & 0 & 1 & 0 & 0 & 0 & 57 & 58 \\
 & DeepSeek-V4.1-Flash & 1 & 0 & 1 & 126 & 0 & 24 & 152 \\
 & Qwen4-Max & 0 & 0 & 0 & 0 & 3 & 22 & 25 \\
\midrule
\multicolumn{2}{@{}l}{Total} & 2 & 80 & 1 & 202 & 267 & 320 & 872 \\
\bottomrule
\end{tabular*}
\end{table}

\clearpage
\section{Complete Rate--Distortion Results}
\label{sec:app-results}
\pdfbookmark[2]{Downstream BD-rates}{app-bd-summary}
\noindent Across all seven split points, we compare the five agents' codecs with ORFC in terms of bitrate, task performance, and coding time.
\mbox{GPT-6.3 Astra} outperforms ORFC in all 21 comparisons and ranks first in 20 (\mbox{\cref{tab:app-bd}}). \mbox{GPT-6.2 Astra} achieves the lowest BD-rate for depth estimation at DINOv3 block~20.

\begin{table}[!ht]
\reporttableformat
\renewcommand{\arraystretch}{1.23}
\caption{Downstream BD-rate (\%) relative to ORFC.}
\label{tab:app-bd}
\begin{tabular*}{\linewidth}{@{\extracolsep{\fill}}clccccc@{}}
\toprule
\textbf{Block} & \textbf{Task} & \multicolumn{1}{c}{\shortstack{\textbf{GPT-6.3}\\\textbf{Astra}}} & \multicolumn{1}{c}{\shortstack{\textbf{GPT-6.2}\\\textbf{Astra}}} & \multicolumn{1}{c}{\shortstack{\textbf{GPT-6.1}\\\textbf{Terra}}} & \textbf{DeepSeek-V4.1-Flash} & \textbf{Qwen4-Max} \\
\midrule
\multicolumn{7}{@{}l}{\textbf{DINOv3}} \\
\midrule
\multirow{3}{*}{5} & Segmentation & $\mathbf{-76.51}$ & $-69.42$ & $-12.27$ & $+47.46$ & $+131.10$ \\
 & Depth estimation & $\mathbf{-98.19}$\rlap{\,\textsuperscript{est.}} & $-97.93$\rlap{\,\textsuperscript{est.}} & $-90.00$\rlap{\,\textsuperscript{est.}} & $-38.67$ & $+129.90$ \\
 & Reconstruction & $\mathbf{-73.53}$ & $-55.16$ & $-10.21$ & $+190.89$ & $+114.44$ \\
\midrule
\multirow{3}{*}{10} & Segmentation & $\mathbf{-50.96}$ & $-45.47$ & $+29.83$ & $+498.41$ & $+163.90$ \\
 & Depth estimation & $\mathbf{-79.50}$ & $-73.93$ & $-24.54$ & $+399.10$ & $+154.54$ \\
 & Reconstruction & $\mathbf{-82.66}$ & $-59.13$ & $-49.89$ & $+99.79$ & $+0.57$ \\
\bottomrule
\end{tabular*}
\end{table}

\noindent On SigLIP2 block~24, \mbox{GPT-6.3 Astra} reaches 71.40\% top-1 accuracy at 0.061~BPFP. At this rate, encoding and decoding take 25.28 and 3.90~ms per image, respectively (\cref{tab:app-rate_quality,tab:app-coding_time}).

\clearpage
\begin{table}[!ht]
\reporttableformat
\pdfbookmark[2]{Rate and task performance}{app-rates}
\pdfbookmark[3]{DINOv3 block 5}{app-rates-5}
\renewcommand{\arraystretch}{0.91}
\caption{Rate and task performance at each operating point on DINOv3 block~5.}
\label{tab:app-rate_quality}
\begin{tabular*}{\linewidth}{@{\extracolsep{\fill}}lcrrrrrr@{}}
\toprule
 &  & \multicolumn{2}{c}{\textbf{Segmentation}} & \multicolumn{2}{c}{\textbf{Depth estimation}} & \multicolumn{2}{c}{\textbf{Reconstruction}} \\
\cmidrule(lr){3-4}\cmidrule(lr){5-6}\cmidrule(lr){7-8}
\textbf{Method} & \textbf{Point} & \textbf{BPFP} & \textbf{mIoU (\%)} & \textbf{BPFP} & \textbf{RMSE} & \textbf{BPFP} & \textbf{PSNR (dB)} \\
\midrule
GPT-6.3 Astra & 1 & 0.005100 & 30.13 & 0.004920 & 0.5864 & 0.004902 & 16.99 \\
 & 2 & 0.008007 & 36.19 & 0.007439 & 0.5233 & 0.008037 & 17.39 \\
 & 3 & 0.014086 & 43.18 & 0.012265 & 0.4714 & 0.014795 & 17.77 \\
 & 4 & 0.028725 & 46.84 & 0.023711 & 0.4148 & 0.032952 & 18.41 \\
 & 5 & 0.062329 & 49.19 & 0.051749 & 0.3812 & 0.071026 & 18.88 \\
 & 6 & 0.178436 & 52.15 & 0.145818 & 0.3634 & 0.189350 & 18.93 \\
\bottomrule
\end{tabular*}
\end{table}

\clearpage
\begin{table}[!ht]
\reporttableformat
\pdfbookmark[3]{DINOv3 block 10}{app-rates-10}
\renewcommand{\arraystretch}{0.91}
\ContinuedFloat
\caption[]{Rate and task performance at each operating point on DINOv3 block~10. \textit{(continued)}}
\begin{tabular*}{\linewidth}{@{\extracolsep{\fill}}lcrrrrrr@{}}
\toprule
 &  & \multicolumn{2}{c}{\textbf{Segmentation}} & \multicolumn{2}{c}{\textbf{Depth estimation}} & \multicolumn{2}{c}{\textbf{Reconstruction}} \\
\cmidrule(lr){3-4}\cmidrule(lr){5-6}\cmidrule(lr){7-8}
\textbf{Method} & \textbf{Point} & \textbf{BPFP} & \textbf{mIoU (\%)} & \textbf{BPFP} & \textbf{RMSE} & \textbf{BPFP} & \textbf{PSNR (dB)} \\
\midrule
GPT-6.3 Astra & 1 & 0.002524 & 10.00 & 0.003044 & 0.7145 & 0.002825 & 15.57 \\
 & 2 & 0.006152 & 14.65 & 0.006072 & 0.6038 & 0.006451 & 16.42 \\
 & 3 & 0.014419 & 44.33 & 0.014286 & 0.4783 & 0.013801 & 17.70 \\
 & 4 & 0.025738 & 50.12 & 0.025079 & 0.4546 & 0.025989 & 18.23 \\
 & 5 & 0.046884 & 51.72 & 0.045460 & 0.4411 & 0.049861 & 18.51 \\
 & 6 & 0.092339 & 52.41 & 0.089584 & 0.4088 & 0.102544 & 18.74 \\
\bottomrule
\end{tabular*}
\end{table}

\clearpage
\begin{table}[!ht]
\reporttableformat
\pdfbookmark[3]{DINOv3 block 15}{app-rates-15}
\renewcommand{\arraystretch}{0.91}
\ContinuedFloat
\caption[]{Rate and task performance at each operating point on DINOv3 block~15. \textit{(continued)}}
\begin{tabular*}{\linewidth}{@{\extracolsep{\fill}}lcrrrrrr@{}}
\toprule
 &  & \multicolumn{2}{c}{\textbf{Segmentation}} & \multicolumn{2}{c}{\textbf{Depth estimation}} & \multicolumn{2}{c}{\textbf{Reconstruction}} \\
\cmidrule(lr){3-4}\cmidrule(lr){5-6}\cmidrule(lr){7-8}
\textbf{Method} & \textbf{Point} & \textbf{BPFP} & \textbf{mIoU (\%)} & \textbf{BPFP} & \textbf{RMSE} & \textbf{BPFP} & \textbf{PSNR (dB)} \\
\midrule
GPT-6.3 Astra & 1 & 0.001906 & 17.99 & 0.001875 & 0.7130 & 0.001662 & 13.45 \\
 & 2 & 0.003267 & 25.64 & 0.003277 & 0.5936 & 0.002880 & 14.12 \\
 & 3 & 0.007679 & 36.12 & 0.007592 & 0.5169 & 0.007476 & 15.20 \\
 & 4 & 0.015300 & 42.93 & 0.014859 & 0.4761 & 0.016276 & 16.09 \\
 & 5 & 0.029210 & 47.20 & 0.028340 & 0.4264 & 0.031749 & 16.77 \\
 & 6 & 0.092922 & 50.50 & 0.093870 & 0.3823 & 0.081348 & 17.57 \\
\bottomrule
\end{tabular*}
\end{table}

\clearpage
\begin{table}[!ht]
\reporttableformat
\pdfbookmark[3]{DINOv3 block 20}{app-rates-20}
\renewcommand{\arraystretch}{0.91}
\ContinuedFloat
\caption[]{Rate and task performance at each operating point on DINOv3 block~20. \textit{(continued)}}
\begin{tabular*}{\linewidth}{@{\extracolsep{\fill}}lcrrrrrr@{}}
\toprule
 &  & \multicolumn{2}{c}{\textbf{Segmentation}} & \multicolumn{2}{c}{\textbf{Depth estimation}} & \multicolumn{2}{c}{\textbf{Reconstruction}} \\
\cmidrule(lr){3-4}\cmidrule(lr){5-6}\cmidrule(lr){7-8}
\textbf{Method} & \textbf{Point} & \textbf{BPFP} & \textbf{mIoU (\%)} & \textbf{BPFP} & \textbf{RMSE} & \textbf{BPFP} & \textbf{PSNR (dB)} \\
\midrule
GPT-6.3 Astra & 1 & 0.000322 & 13.87 & 0.000313 & 1.2012 & 0.000504 & 11.56 \\
 & 2 & 0.000922 & 22.31 & 0.000963 & 1.0217 & 0.001201 & 12.25 \\
 & 3 & 0.002664 & 31.65 & 0.002824 & 0.8666 & 0.003118 & 12.91 \\
 & 4 & 0.007564 & 39.74 & 0.007798 & 0.7352 & 0.009199 & 13.81 \\
 & 5 & 0.025114 & 47.03 & 0.025061 & 0.6429 & 0.025051 & 14.82 \\
 & 6 & 0.066740 & 50.02 & 0.068732 & 0.5665 & 0.084790 & 16.32 \\
\bottomrule
\end{tabular*}
\end{table}

\clearpage
\begin{table}[!ht]
\reporttableformat
\pdfbookmark[3]{SigLIP2 block 8}{app-rates-8}
\renewcommand{\arraystretch}{1}
\ContinuedFloat
\caption[]{Rate and task performance at each operating point on SigLIP2 block~8. \textit{(continued)}}
\begin{tabular*}{\linewidth}{@{\extracolsep{\fill}}lcrrrrrr@{}}
\toprule
 &  & \multicolumn{2}{c}{\textbf{Classification}} & \multicolumn{2}{c}{\textbf{Retrieval}} & \multicolumn{2}{c}{\textbf{Reconstruction}} \\
\cmidrule(lr){3-4}\cmidrule(lr){5-6}\cmidrule(lr){7-8}
\textbf{Method} & \textbf{Point} & \textbf{BPFP} & \textbf{Acc@1 (\%)} & \textbf{BPFP} & \textbf{R@1 (\%)} & \textbf{BPFP} & \textbf{PSNR (dB)} \\
\midrule
GPT-6.3 Astra & 1 & 0.007449 & 62.20 & 0.007546 & 78.60 & 0.007449 & 17.71 \\
 & 2 & 0.010514 & 67.00 & 0.010614 & 83.60 & 0.010514 & 18.28 \\
 & 3 & 0.018221 & 69.60 & 0.018436 & 84.40 & 0.018221 & 18.93 \\
 & 4 & 0.037635 & 71.20 & 0.038313 & 85.40 & 0.037635 & 20.11 \\
 & 5 & 0.080550 & 71.00 & 0.081906 & 86.40 & 0.080550 & 20.74 \\
 & 6 & 0.202241 & 71.60 & 0.206340 & 86.60 & 0.202241 & 21.08 \\
\bottomrule
\end{tabular*}
\end{table}

\clearpage
\begin{table}[!ht]
\reporttableformat
\pdfbookmark[3]{SigLIP2 block 16}{app-rates-16}
\renewcommand{\arraystretch}{1}
\ContinuedFloat
\caption[]{Rate and task performance at each operating point on SigLIP2 block~16. \textit{(continued)}}
\begin{tabular*}{\linewidth}{@{\extracolsep{\fill}}lcrrrrrr@{}}
\toprule
 &  & \multicolumn{2}{c}{\textbf{Classification}} & \multicolumn{2}{c}{\textbf{Retrieval}} & \multicolumn{2}{c}{\textbf{Reconstruction}} \\
\cmidrule(lr){3-4}\cmidrule(lr){5-6}\cmidrule(lr){7-8}
\textbf{Method} & \textbf{Point} & \textbf{BPFP} & \textbf{Acc@1 (\%)} & \textbf{BPFP} & \textbf{R@1 (\%)} & \textbf{BPFP} & \textbf{PSNR (dB)} \\
\midrule
GPT-6.3 Astra & 1 & 0.004753 & 41.00 & 0.004650 & 54.80 & 0.004753 & 13.27 \\
 & 2 & 0.010761 & 65.20 & 0.011122 & 78.00 & 0.010761 & 14.55 \\
 & 3 & 0.017131 & 67.40 & 0.018138 & 83.60 & 0.017131 & 15.45 \\
 & 4 & 0.028912 & 69.40 & 0.030807 & 85.00 & 0.028912 & 16.44 \\
 & 5 & 0.073837 & 70.80 & 0.080704 & 85.40 & 0.073837 & 18.08 \\
 & 6 & 0.185906 & 71.00 & 0.199905 & 86.00 & 0.185906 & 19.54 \\
\bottomrule
\end{tabular*}
\end{table}

\clearpage
\begin{table}[!ht]
\reporttableformat
\pdfbookmark[3]{SigLIP2 block 24}{app-rates-24}
\renewcommand{\arraystretch}{1}
\ContinuedFloat
\caption[]{Rate and task performance at each operating point on SigLIP2 block~24. \textit{(continued)}}
\begin{tabular*}{\linewidth}{@{\extracolsep{\fill}}lcrrrrrr@{}}
\toprule
 &  & \multicolumn{2}{c}{\textbf{Classification}} & \multicolumn{2}{c}{\textbf{Retrieval}} & \multicolumn{2}{c}{\textbf{Reconstruction}} \\
\cmidrule(lr){3-4}\cmidrule(lr){5-6}\cmidrule(lr){7-8}
\textbf{Method} & \textbf{Point} & \textbf{BPFP} & \textbf{Acc@1 (\%)} & \textbf{BPFP} & \textbf{R@1 (\%)} & \textbf{BPFP} & \textbf{PSNR (dB)} \\
\midrule
GPT-6.3 Astra & 1 & 0.001404 & 59.00 & 0.000998 & 45.40 & 0.001404 & 11.68 \\
 & 2 & 0.004155 & 67.00 & 0.003395 & 71.40 & 0.004155 & 12.41 \\
 & 3 & 0.010667 & 70.40 & 0.009944 & 80.40 & 0.010667 & 13.49 \\
 & 4 & 0.024539 & 71.20 & 0.024801 & 86.40 & 0.024539 & 14.56 \\
 & 5 & 0.060506 & 71.40 & 0.064521 & 85.80 & 0.060506 & 15.64 \\
 & 6 & 0.186768 & 71.40 & 0.208176 & 86.60 & 0.186768 & 17.07 \\
\bottomrule
\end{tabular*}
\end{table}

\clearpage
\begin{table}[!ht]
\reporttableformat
\pdfbookmark[2]{Encoding and decoding times}{app-times}
\pdfbookmark[3]{DINOv3 block 5}{app-times-5}
\renewcommand{\arraystretch}{0.91}
\caption{Mean encoding and decoding times (ms per image) on DINOv3 block~5.}
\label{tab:app-coding_time}
\begin{tabular*}{\linewidth}{@{\extracolsep{\fill}}lcrrrrrr@{}}
\toprule
 &  & \multicolumn{2}{c}{\textbf{Segmentation}} & \multicolumn{2}{c}{\textbf{Depth estimation}} & \multicolumn{2}{c}{\textbf{Reconstruction}} \\
\cmidrule(lr){3-4}\cmidrule(lr){5-6}\cmidrule(lr){7-8}
\textbf{Method} & \textbf{Point} & \textbf{Enc.} & \textbf{Dec.} & \textbf{Enc.} & \textbf{Dec.} & \textbf{Enc.} & \textbf{Dec.} \\
\midrule
GPT-6.3 Astra & 1 & 5.37 & 9.26 & 2.42 & 3.09 & 1.91 & 1.95 \\
 & 2 & 5.11 & 8.21 & 2.31 & 3.20 & 1.65 & 1.97 \\
 & 3 & 5.14 & 9.60 & 2.44 & 3.90 & 1.68 & 2.17 \\
 & 4 & 5.12 & 10.14 & 2.77 & 5.08 & 1.77 & 2.32 \\
 & 5 & 5.42 & 10.86 & 2.98 & 5.74 & 1.88 & 2.57 \\
 & 6 & 6.30 & 12.21 & 3.98 & 7.93 & 2.07 & 3.06 \\
\bottomrule
\end{tabular*}
\end{table}

\clearpage
\begin{table}[!ht]
\reporttableformat
\pdfbookmark[3]{DINOv3 block 10}{app-times-10}
\renewcommand{\arraystretch}{0.91}
\ContinuedFloat
\caption[]{Mean encoding and decoding times (ms per image) on DINOv3 block~10. \textit{(continued)}}
\begin{tabular*}{\linewidth}{@{\extracolsep{\fill}}lcrrrrrr@{}}
\toprule
 &  & \multicolumn{2}{c}{\textbf{Segmentation}} & \multicolumn{2}{c}{\textbf{Depth estimation}} & \multicolumn{2}{c}{\textbf{Reconstruction}} \\
\cmidrule(lr){3-4}\cmidrule(lr){5-6}\cmidrule(lr){7-8}
\textbf{Method} & \textbf{Point} & \textbf{Enc.} & \textbf{Dec.} & \textbf{Enc.} & \textbf{Dec.} & \textbf{Enc.} & \textbf{Dec.} \\
\midrule
GPT-6.3 Astra & 1 & 47.81 & 15.60 & 3.49 & 2.23 & 2.52 & 1.15 \\
 & 2 & 57.49 & 15.57 & 4.37 & 2.62 & 3.09 & 1.29 \\
 & 3 & 30.65 & 5.15 & 4.49 & 2.83 & 2.71 & 1.28 \\
 & 4 & 26.59 & 5.95 & 4.55 & 3.89 & 2.48 & 1.56 \\
 & 5 & 149.31 & 51.57 & 4.73 & 4.29 & 2.67 & 1.66 \\
 & 6 & 151.04 & 53.95 & 6.68 & 6.73 & 3.01 & 2.29 \\
\bottomrule
\end{tabular*}
\end{table}

\clearpage
\begin{table}[!ht]
\reporttableformat
\pdfbookmark[3]{DINOv3 block 15}{app-times-15}
\renewcommand{\arraystretch}{0.91}
\ContinuedFloat
\caption[]{Mean encoding and decoding times (ms per image) on DINOv3 block~15. \textit{(continued)}}
\begin{tabular*}{\linewidth}{@{\extracolsep{\fill}}lcrrrrrr@{}}
\toprule
 &  & \multicolumn{2}{c}{\textbf{Segmentation}} & \multicolumn{2}{c}{\textbf{Depth estimation}} & \multicolumn{2}{c}{\textbf{Reconstruction}} \\
\cmidrule(lr){3-4}\cmidrule(lr){5-6}\cmidrule(lr){7-8}
\textbf{Method} & \textbf{Point} & \textbf{Enc.} & \textbf{Dec.} & \textbf{Enc.} & \textbf{Dec.} & \textbf{Enc.} & \textbf{Dec.} \\
\midrule
GPT-6.3 Astra & 1 & 7.12 & 11.42 & 4.16 & 7.50 & 2.32 & 3.41 \\
 & 2 & 6.64 & 11.49 & 4.23 & 7.41 & 2.32 & 3.53 \\
 & 3 & 6.84 & 11.45 & 4.24 & 6.79 & 2.35 & 3.49 \\
 & 4 & 7.12 & 11.14 & 4.22 & 6.38 & 2.34 & 3.52 \\
 & 5 & 6.31 & 10.22 & 4.12 & 6.62 & 2.32 & 3.59 \\
 & 6 & 7.59 & 11.31 & 5.22 & 8.06 & 2.79 & 3.69 \\
\bottomrule
\end{tabular*}
\end{table}

\clearpage
\begin{table}[!ht]
\reporttableformat
\pdfbookmark[3]{DINOv3 block 20}{app-times-20}
\renewcommand{\arraystretch}{0.91}
\ContinuedFloat
\caption[]{Mean encoding and decoding times (ms per image) on DINOv3 block~20. \textit{(continued)}}
\begin{tabular*}{\linewidth}{@{\extracolsep{\fill}}lcrrrrrr@{}}
\toprule
 &  & \multicolumn{2}{c}{\textbf{Segmentation}} & \multicolumn{2}{c}{\textbf{Depth estimation}} & \multicolumn{2}{c}{\textbf{Reconstruction}} \\
\cmidrule(lr){3-4}\cmidrule(lr){5-6}\cmidrule(lr){7-8}
\textbf{Method} & \textbf{Point} & \textbf{Enc.} & \textbf{Dec.} & \textbf{Enc.} & \textbf{Dec.} & \textbf{Enc.} & \textbf{Dec.} \\
\midrule
GPT-6.3 Astra & 1 & 63.29 & 60.83 & 17.48 & 8.42 & 8.08 & 6.40 \\
 & 2 & 106.28 & 10.58 & 21.40 & 8.55 & 9.03 & 6.57 \\
 & 3 & 21.65 & 11.95 & 21.83 & 9.56 & 8.35 & 7.35 \\
 & 4 & 21.47 & 10.57 & 21.65 & 9.09 & 8.06 & 8.32 \\
 & 5 & 21.46 & 11.50 & 22.10 & 9.45 & 8.23 & 7.49 \\
 & 6 & 7.25 & 12.90 & 5.53 & 10.31 & 4.07 & 8.29 \\
\bottomrule
\end{tabular*}
\end{table}

\clearpage
\begin{table}[!ht]
\reporttableformat
\pdfbookmark[3]{SigLIP2 block 8}{app-times-8}
\renewcommand{\arraystretch}{1}
\ContinuedFloat
\caption[]{Mean encoding and decoding times (ms per image) on SigLIP2 block~8. \textit{(continued)}}
\begin{tabular*}{\linewidth}{@{\extracolsep{\fill}}lcrrrrrr@{}}
\toprule
 &  & \multicolumn{2}{c}{\textbf{Classification}} & \multicolumn{2}{c}{\textbf{Retrieval}} & \multicolumn{2}{c}{\textbf{Reconstruction}} \\
\cmidrule(lr){3-4}\cmidrule(lr){5-6}\cmidrule(lr){7-8}
\textbf{Method} & \textbf{Point} & \textbf{Enc.} & \textbf{Dec.} & \textbf{Enc.} & \textbf{Dec.} & \textbf{Enc.} & \textbf{Dec.} \\
\midrule
GPT-6.3 Astra & 1 & 30.17 & 4.49 & 30.18 & 3.93 & 30.31 & 3.99 \\
 & 2 & 24.25 & 3.88 & 24.18 & 3.66 & 24.27 & 3.61 \\
 & 3 & 24.34 & 3.89 & 24.56 & 3.94 & 24.09 & 3.77 \\
 & 4 & 23.70 & 5.56 & 23.82 & 5.21 & 24.18 & 5.06 \\
 & 5 & 24.61 & 5.09 & 24.16 & 5.19 & 24.48 & 5.61 \\
 & 6 & 24.34 & 5.34 & 24.61 & 5.29 & 23.97 & 5.14 \\
\bottomrule
\end{tabular*}
\end{table}

\clearpage
\begin{table}[!ht]
\reporttableformat
\pdfbookmark[3]{SigLIP2 block 16}{app-times-16}
\renewcommand{\arraystretch}{1}
\ContinuedFloat
\caption[]{Mean encoding and decoding times (ms per image) on SigLIP2 block~16. \textit{(continued)}}
\begin{tabular*}{\linewidth}{@{\extracolsep{\fill}}lcrrrrrr@{}}
\toprule
 &  & \multicolumn{2}{c}{\textbf{Classification}} & \multicolumn{2}{c}{\textbf{Retrieval}} & \multicolumn{2}{c}{\textbf{Reconstruction}} \\
\cmidrule(lr){3-4}\cmidrule(lr){5-6}\cmidrule(lr){7-8}
\textbf{Method} & \textbf{Point} & \textbf{Enc.} & \textbf{Dec.} & \textbf{Enc.} & \textbf{Dec.} & \textbf{Enc.} & \textbf{Dec.} \\
\midrule
GPT-6.3 Astra & 1 & 12.65 & 2.11 & 12.49 & 2.00 & 12.49 & 2.22 \\
 & 2 & 18.96 & 4.49 & 18.47 & 4.59 & 18.69 & 4.47 \\
 & 3 & 18.98 & 4.75 & 18.72 & 5.03 & 19.13 & 5.00 \\
 & 4 & 20.52 & 5.46 & 18.85 & 5.20 & 18.50 & 5.15 \\
 & 5 & 18.41 & 2.87 & 18.45 & 2.93 & 18.38 & 2.97 \\
 & 6 & 18.86 & 3.42 & 18.48 & 3.16 & 18.38 & 3.28 \\
\bottomrule
\end{tabular*}
\end{table}

\clearpage
\begin{table}[!ht]
\reporttableformat
\pdfbookmark[3]{SigLIP2 block 24}{app-times-24}
\renewcommand{\arraystretch}{1}
\ContinuedFloat
\caption[]{Mean encoding and decoding times (ms per image) on SigLIP2 block~24. \textit{(continued)}}
\begin{tabular*}{\linewidth}{@{\extracolsep{\fill}}lcrrrrrr@{}}
\toprule
 &  & \multicolumn{2}{c}{\textbf{Classification}} & \multicolumn{2}{c}{\textbf{Retrieval}} & \multicolumn{2}{c}{\textbf{Reconstruction}} \\
\cmidrule(lr){3-4}\cmidrule(lr){5-6}\cmidrule(lr){7-8}
\textbf{Method} & \textbf{Point} & \textbf{Enc.} & \textbf{Dec.} & \textbf{Enc.} & \textbf{Dec.} & \textbf{Enc.} & \textbf{Dec.} \\
\midrule
GPT-6.3 Astra & 1 & 27.05 & 3.26 & 26.65 & 3.23 & 26.33 & 3.11 \\
 & 2 & 28.37 & 3.13 & 27.62 & 3.26 & 27.35 & 2.87 \\
 & 3 & 28.88 & 3.29 & 28.67 & 3.01 & 27.32 & 2.89 \\
 & 4 & 27.92 & 3.97 & 26.86 & 3.28 & 26.51 & 3.22 \\
 & 5 & 25.28 & 3.90 & 24.94 & 3.88 & 24.85 & 4.02 \\
 & 6 & 26.83 & 3.52 & 26.69 & 3.55 & 27.69 & 3.48 \\
\bottomrule
\end{tabular*}
\end{table}

\clearpage

\end{document}